\documentclass[acmsmall,screen,nonacm]{acmart}

\usepackage[english]{babel}
\usepackage{booktabs}
\usepackage{tabularx}
\usepackage{amsmath}
\usepackage{array}
\usepackage{colortbl}
\usepackage{longtable}
\usepackage{graphicx}
\usepackage{mdframed}
\usepackage{rotating}
\usepackage{multirow}
\usepackage[most]{tcolorbox}
\usepackage{makecell}
\usepackage{siunitx}
\usepackage{dcolumn}
\usepackage{xspace}
\usepackage{needspace}

\newtcolorbox{gapbox}[1]{
    enhanced,
    colback=white,
    colframe=black,
    colbacktitle=black!10,
    coltitle=black,
    boxrule=0.6pt,
    titlerule=0.6pt,
    arc=2pt,
    fonttitle=\normalfont,
    title={#1},
    left=4pt, right=4pt,
    top=4pt, bottom=4pt,
    toptitle=3pt, bottomtitle=3pt,
    before skip=1em,
    after skip=1em
}

\newmdenv[
  topline=true,
  bottomline=true,
  rightline=false,
  leftline=false,
  linewidth=1.5pt,
  skipabove=4pt plus 1pt minus 1pt,
  skipbelow=4pt plus 1pt minus 1pt,
  innertopmargin=4pt,
  innerbottommargin=4pt
]{findingbox}

\setcopyright{none}
\renewcommand{\footnotetextcopyrightpermission}[1]{}
\authorsaddresses{}
\begin{document}

\title{A Systematization of Synthetic Network Data Augmentation}
\author{Zerui Chen}
\affiliation{\institution{University of Hong Kong}\country{Hong Kong SAR, China}}
\email{u3014898@connect.hku.hk}

\author{Xinchen Zhang}
\affiliation{\institution{Northeastern University}\country{China}}
\email{zhangxinchen@cse.neu.edu.cn}

\author{Fenghao Dong}
\affiliation{\institution{Carnegie Mellon University}\country{USA}}
\email{fenghaod@andrew.cmu.edu}

\author{Yucheng Yin}
\affiliation{\institution{Conviva}\country{USA}}
\email{sniperyyc@gmail.com}

\author{Vyas Sekar}
\affiliation{\institution{Carnegie Mellon University}\country{USA}}
\email{vsekar@andrew.cmu.edu}

\author{Shinan Liu}
\affiliation{\institution{University of Hong Kong}\country{Hong Kong SAR, China}}
\email{shinan6@hku.hk}

\renewcommand{\shortauthors}{Chen et al.}

\begin{abstract}
The scarcity of high-quality labeled data has significantly challenged the training of robust models for networking applications, such as resource optimization, performance prediction, and intrusion detection.
However, whether synthetic data improves downstream utility remains debated. Existing studies report both improvements and degradation, each under its own setup and without a unified description of the strategy. 
We therefore identify the two key design choices that define the augmentation strategy: {\em where to sample} (data source) and {\em what to generate} (generation target), and use them to taxonomize prior work. 
We build a unified evaluation framework and benchmark 7 generative models on 5 network datasets spanning telemetry records, NetFlow records, and packet captures,
across 18,611 downstream training runs. 
This systematization reveals several key insights.  
First, synthetic augmentation does not have a universally effective strategy; its effectiveness depends on the data context.
Second, source selection balances gains and losses: historical augmentation leads in average classification gains, while local augmentation limits average losses most in anomaly detection and regression.
Third, conditional generation by mixing up data attributes provides the most reliable default, while conditioning on rare classes provides high-risk, high-reward augmentation.
Fourth, combining multiple synthesis strategies has strong potential, but selecting effective recipes remains an open problem.
We provide practitioners and researchers with guidelines for more reliable data augmentation for networking.

\end{abstract}

\maketitle
\hypersetup{pdfauthor={Zerui Chen, Xinchen Zhang, Fenghao Dong, Yucheng Yin, Vyas Sekar, Shinan Liu}}

\section{Introduction}
Machine learning methods support a wide range of networking tasks, including resource optimization~\cite{chen2018auto,wan2025cato,liu2024serveflow}, network performance prediction~\cite{ferriol2023routenet,liu2023leaf}, and intrusion detection~\cite{melicias2024gpt,constantin2024exploring,rahman2024syn,zhang2024aoc,zhang2025continual,gupta2025generative}.
Training robust network models requires large volumes of high-quality data. However, obtaining such data at scale is difficult because expert annotation is costly~\cite{sommer2010outside,singla2019overcoming}, historical records are costly to retain~\cite{jordaney2017transcend,pendlebury2019tesseract}, security events are long-tailed~\cite{shanmugam2024addressing}, and raw traffic is hard to share across organizations due to privacy, security, and compliance constraints~\cite{yin2022practical}.

As generative models become more capable of producing high-fidelity data, synthetic data has emerged as a promising way to expand limited network  datasets~\cite{jiang2024netdiffusion,chu2026netssm,sivaroopan2024netdiffus,yin2022practical}.
Several studies generate samples conditioned on minority attack labels or on metadata (contextual record attributes such as device, service, location, and radio settings) to expand scarce regions of the local distribution~\cite{zhao2024enhancing,vu2022deep,mwiga2026generative,sun2022appshot,hui2023large,zhang2025packetdiff,skocaj2024gumble,liu2025poster}.
Other studies train generators on historical data or on data from other organizations, so that synthetic records can reproduce past distributions on demand or be shared in place of raw traffic~\cite{zhou2026prvtel,dongtackling,gong2024zoom2net,wang2025resolving,zhao2021fed,lomurno2022sgde,xin2020private,rasouli2020fedgan,feng2025cgfl,duy2024fed}.

However, whether synthetic data reliably benefits downstream network tasks remains debated, and the existing empirical evidence is inconclusive. 
On the one hand, a growing body of work reports consistent improvements in intrusion detection, anomaly detection, and traffic classification~\cite{kumar2023synthetic,dina2022effect,alabsi2023conditional,wang2020packetcgan,liu2022intrusion}. 
On the other hand, when a generative model is trained on data produced by earlier generations of models, the resulting model collapse gradually removes the tails of the original distribution and compounds errors across generations~\cite{shumailov2024ai}.

These divergent findings are often attributable to differences in datasets, generative models, and evaluation settings. 
A number of surveys and benchmarks review synthetic data generation for network  ~\cite{sivaroopan2026comprehensive,gimenez2025synthetic,dunmore2023comprehensive,hu2024sok,qian2023synthcity}.
They organize methods by architecture and compare generators through fidelity, utility, and privacy metrics, or through results reported by the original papers~\cite{zhang2026tabquerybench}.
However, most of them review the literature without re-evaluating the surveyed methods, and they focus on augmenting models with synthetic data generated from local records.
Direct comparisons of augmentation strategies across diverse generative approaches within a unified framework remain underexplored.
These observations underscore a critical need to systematically organize existing strategies along comparable dimensions and empirically benchmark them under a unified framework, providing clear and actionable guidance for practitioners.

\begin{figure*}
    \centering
    \includegraphics[width=0.9\textwidth]{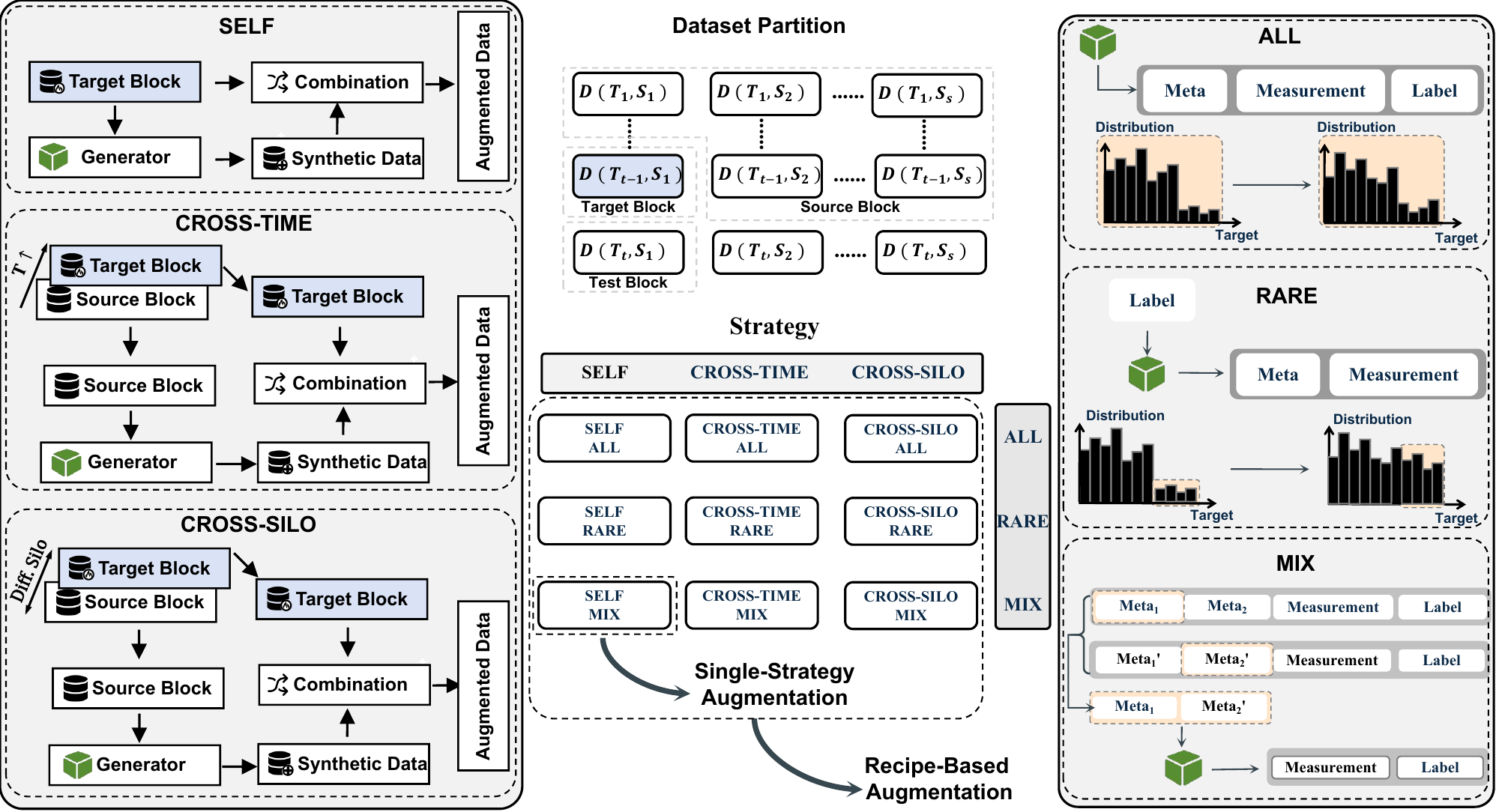}
    \caption{\textbf{Data Source--Generation Target design space and augmentation framework.}
    Data Source (left) and Generation Target (right) define nine strategies.
    Time-silo blocks (center) support single-strategy augmentation and weighted recipes.}
    \label{fig:design-space}
    \vspace{-4pt}
\end{figure*}

To address these gaps, this paper systematizes synthetic data augmentation for network data and empirically benchmarks augmentation strategies under a unified framework. Our work goes beyond existing surveys through the following contributions:
\begin{enumerate}
\item \textbf{Developing a Unifying Design Space.} We define a \emph{synthetic augmentation strategy} as the combination of two dimensions: the \emph{Data Source}, which specifies the data on which the generator is trained, and the \emph{Generation Target}, which specifies what part of the data is synthesized. The Data Source can be the current training block (\textsc{Self}), past blocks of the same silo (\textsc{Cross-Time}), or other silos (\textsc{Cross-Silo}), where a silo denotes a data-holding boundary such as an organization or a network partition. The Generation Target  can be the full distribution (\textsc{All}), rare labels (\textsc{Rare}), or underrepresented metadata combinations (\textsc{Mix}). The two dimensions form a $3\times3$ design space (Figure~\ref{fig:design-space}, detailed in Sec.~\ref{sec:design-space}) that categorizes existing works and reveals uncovered opportunities.

\item \textbf{Conducting a Broad and Unified Empirical Evaluation.} We build an evaluation framework %
(detailed in Sec.~\ref{sec:evaluation-pipeline})
that benchmarks all strategies under consistent conditions. 
Using this framework, we evaluate 7 generative models from five architecture families (GAN, variational autoencoder, diffusion model, autoregressive transformer, and state-space model) on 5 network datasets.
The datasets span three data types (NetFlow records, telemetry records, and packet captures) and four task types (device identification, anomaly detection, performance and availability forecasting, and website fingerprinting).
In total, the evaluation covers 18,611 experiments across 148 evaluation settings.

\item \textbf{Identifying Actionable Insights and Guiding Future Research.} Based on our systematic findings, we derive practical guidelines (detailed in Sec.~\ref{sec:guildline}) for practitioners and identify open challenges and promising directions for future research in this domain.
\end{enumerate}

\noindent\textbf{Summary of Findings.} Our comprehensive evaluation of 7 generative models across 5 network datasets yields several critical insights into synthetic data augmentation (detailed in Secs.~\ref{sec:rq1}--\ref{sec:rq2}):
\begin{enumerate}
\item Synthetic augmentation does not have a universally effective strategy; its effectiveness depends on the data context.

\item Data Source selection depends on whether the priority is increasing gains or limiting losses. \textsc{Cross-Time} provides the largest average classification gain, while \textsc{Self} has the smallest average losses in anomaly detection and regression.

\item Generation target selection requires balancing gain and reliability; \textsc{MIX} provides the most reliable default, while \textsc{RARE} provides high-risk, high-reward augmentation.

\item Combining multiple synthesis strategies has strong potential, but selecting effective recipes without oracle information remains an open problem.
\end{enumerate}

Based on these results, we further summarize practical guidelines (Section~\ref{sec:guildline}) for using synthetic augmentation in network tasks, together with open problems for the research community.
The guidelines recommend evaluating \textsc{Cross-Time} first
for classification and retaining the no-augmentation baseline
for anomaly detection and regression, with \textsc{Self} as an initial candidate when augmentation is pursued.
The guidelines also discuss when to consider \textsc{Cross-Silo}, how to select a generation target, how to compare real and synthetic augmentation, and how to choose augmentation amounts.
For the research community, we identify two directions: adaptive augmentation systems that diagnose model weaknesses before generating data, and network foundation models that interact with the environment under security and privacy constraints.

\newcommand{\epoch}{E}             %
\newcommand{\datasilo}{D}          %
\newcommand{\databoundaries}{B}    %
\newcommand{\recordattribute}{A}   %
\newcommand{\recordmeasurement}{M} %
\newcommand{\rareclass}{C_{r}}     %
\newcommand{\unseenattr}{A_{u}}    %
\section{Background and Motivation}
Machine learning is widely applied in network tasks.
Many studies develop generative models that synthesize network traffic (Section~\ref{sec:rw-generators}).
Although the augmentation strategies that apply synthetic data to downstream tasks have been studied in many studies (Section~\ref{sec:use-cases}), a unified framework for evaluating their effectiveness has not yet been developed.

\subsection{Generative Models for Network Data}
\label{sec:rw-generators}
Generative methods synthesize network data for data sharing, performance evaluation, and downstream model training.
We organize prior work by the data representation being generated and the underlying generation mechanism.

\textbf{Generative models for telemetry records and NetFlow.}
Network records describe traffic at the flow level, combining header fields with aggregate statistics such as packet counts, byte counts, and inter-arrival times.
These representations support both tabular and time-series generation.

\textit{GAN-based models.}
DoppelGANger~\cite{lin2020using} generates metadata and time-series measurements through separate components, conditioning measurement generation on the metadata to capture their dependencies.
NetShare~\cite{yin2022practical} uses GAN-based generation for packet and flow header records, with data representations and training procedures designed to improve fidelity and scalability.
These methods support network data sharing and evaluation across applications such as telemetry analysis and anomaly detection.

\textit{Variational autoencoders and transformer-based models.}
Tabular generators also provide alternatives to adversarial training.
Gupta et al.~\cite{gupta2025generative} use TVAE and REaLTabFormer to synthesize flow-feature records for intrusion detection under class imbalance and distribution shift.
TVAE generates records through a learned latent representation, whereas REaLTabFormer uses transformer-based generation to model dependencies among record attributes.

\textit{Marginal-based synthesis.}
Statistical synthesis methods generate records by matching selected
distributions of the observed attributes.
NetDPSyn~\cite{sun2024netdpsyn} constructs noisy marginal tables under differential privacy and iteratively updates synthetic records to match these statistics.
Unlike neural generators, its synthesis procedure operates directly on the released marginal distributions.

\textbf{Deep generative models for packet captures.}
Packet captures preserve packet-level traffic structure; generators differ mainly in packet encodings and architectures~\cite{ding2026tracecodec}.

\textit{Diffusion-based models.}
These models encode packet headers as images and fine-tune image diffusion models~\cite{jiang2023generative}.
NetDiffusion~\cite{jiang2024netdiffusion} constrains generation with protocol knowledge for data augmentation, and NetDiffus~\cite{sivaroopan2024netdiffus} represents traffic as time-series images.
Because image encodings discard inter-packet dependencies, the generated traces can violate protocol constraints and often require post-hoc correction.

\textit{Autoregressive and transformer-based models.}
These models tokenize packets into discrete units and generate traffic token by token.
PAC-GPT~\cite{kholgh2023pac} applies GPT-3 to traffic generation, NetGPT~\cite{meng2023netgpt} and TrafficGPT~\cite{qu2024trafficgpt} adapt pretrained transformers to traffic analysis and generation, and TrafficLLM~\cite{cui2025trafficllm} fine-tunes a language model on hexadecimal header tokens.
Token-by-token modeling faithfully captures sequential structure but can reproduce memorized training subsequences~\cite{tran2026quantifying}.

\textit{State-space models.}
State-space models are the most recent paradigm for packet-level generation.
NetSSM~\cite{chu2026netssm} tokenizes headers at the byte level, adds control tokens that mark traffic type and packet boundaries, and generates multi-flow traces through state-aware sequence modeling~\cite{chu2024feasibility}.

\textbf{Surveys for Network Traffic Generation.}
Existing surveys and benchmarks of network traffic synthesis mainly classify the literature by model architecture and task.
Surveys of traffic generator tools classify engineered systems that emit, replay, or shape packets~\cite{zhang2015survey,patil2016survey,adeleke2022network,bistene2025modeling}.
Anande and Leeson classify network traffic generators by GAN architecture~\cite{anande2022generative}.
Marwah and Arlitt organize by the representation of traffic data, namely time series, graphs, and images~\cite{marwah2022deep}.
Sivaroopan et al.\ organize by data type and generation model, from statistical methods to GANs, diffusion models, and transformers~\cite{sivaroopan2026comprehensive}.
NetBench defines five generation tasks on packet header fields, including source and destination IPs, port numbers, and packet length, and compares two generative models by the distance between generated and real field distributions~\cite{qian2024netbench}.

While these works provide a perspective for comparing different network synthesis models, most of their comparisons compile results that the original papers report using different datasets and metrics.
Moreover, they do not compare how different synthesis models benefit downstream tasks under different augmentation strategies within a unified framework.
Our evaluation addresses this gap by measuring the effect of augmentation strategies on downstream task performance across models and network tasks.

\subsection{Use Cases of Synthetic Network Data Augmentation} %
\label{sec:use-cases}

Synthetic data can augment limited high-quality network data for downstream tasks.

\textbf{UC1: Expanding local data diversity under limited data.}
A network operator may hold only a small labeled dataset for training a network model.
A generative model trained on the local data can produce additional samples from the local training distribution.
On the generation side, existing systems synthesize IP header traces, flow and packet traces, and mobile traffic with GANs, diffusion models, and state-space models~\cite{yin2022practical,zhang2024netdiff,zhang2025packetdiff,jiang2024netdiffusion,chu2026netssm,li2024mobile}.
On the augmentation side, most studies target intrusion detection, where synthetic attacks relieve label scarcity and class imbalance~\cite{kumar2023synthetic,zhao2024enhancing,liu2022intrusion,dina2022effect}, and similar augmentation is applied to encrypted traffic classification, IoT attack detection, cloud intrusion detection, and anomaly detection~\cite{wang2020packetcgan,alabsi2023conditional,vu2022deep,mwiga2026generative}.

\textbf{UC2: Reusing history under retention limits.}
Network behavior changes over time, but raw historical records are often unavailable due to storage limits, privacy policies, and capture costs.
Synthetic data offers a way to reuse historical information without retaining raw records.
Some studies store a generative model in place of the raw trace, for packet traces~\cite{dongtackling,dong2026deepcap} and for telemetry~\cite{zhou2026prvtel}.
Others keep only low-resolution aggregates and reconstruct the fine-grained history from them, either from pruned telemetry~\cite{gong2024zoom2net} or from archived flow counters~\cite{wang2025resolving}.

\textbf{UC3: Sharing across organizations.}
Directly sharing network data across organizations can expose privacy~\cite{li2026wifinger}.
Organizations can instead share generated records, which augment local training data without exposing raw records.
Federated generation systems train a shared generator while raw records stay local, optionally with differential privacy, and exchange synthetic records across silos~\cite{rasouli2020fedgan,zhao2021fed,xin2020private,lomurno2022sgde,shankar2024silofuse}.
Federated IDS work uses generative augmentation to mitigate client imbalance and scarce attack samples, including IoT and UAV extensions~\cite{feng2025cgfl,sarkar2024flgan,duy2024fed,nguyen2026federated,zeng2024fga}.

\begin{gapbox}{\textbf{The Key Gap: Existing studies explore synthetic network data generation in isolation without evaluating augmentation strategies systematically.} }
\textbf{What is missing.} 
Generative models have established the feasibility of synthetic network data~\cite{yin2022practical,zhang2024netdiff,jiang2024netdiffusion,zhang2025packetdiff,chu2026netssm}.
However, each study examines a single strategy under its own data, task, and evaluation setting, so the reported benefits cannot be compared across studies.
The field lacks a unified framework for describing augmentation strategies and a common benchmark for evaluating them.
\end{gapbox}

\section{Systematizing Synthetic Data Augmentation}
\label{sec:sok}

This section explains how we unify different network data under the same augmentation framework. We cover our network data model
(Section~\ref{sec:data-model}), organize augmentation strategies (Section~\ref{sec:design-space}), systematize
prior work within the design space (Section~\ref{sec:prior-work}), and identify research gaps (Section~\ref{subsec:gaps}).

\begin{table*}[t]
\centering
\caption{\textbf{The network data model over three data types.}}
\label{tab:data-model-types}

\scriptsize
\setlength{\tabcolsep}{4pt}
\renewcommand{\arraystretch}{1.18}

\begin{tabularx}{\textwidth}{@{}
>{\centering\arraybackslash}m{0.11\textwidth}
>{\centering\arraybackslash}m{0.16\textwidth}
>{\centering\arraybackslash}X
>{\centering\arraybackslash}X
>{\centering\arraybackslash}X@{}}
\toprule
\textbf{Notation} &
\textbf{Meaning} &
\textbf{NetFlow} &
\textbf{Telemetry Records} &
\textbf{PCAP} \\
\midrule

\rowcolor{gray!12}
$S_j$ &
Source boundary (silo) &
Destination AS &
Telemetry location or device &
Capture point or interface \\

$T_i$ &
Collection period (epoch) &
Time chunk of flows &
Telemetry round or interval &
Capture window \\

\rowcolor{gray!12}
$\recordattribute$ &
Metadata &
Ports, protocol, and AS fields &
Device, radio, and location context &
TLS cipher suite and browser \\

$\recordmeasurement$ &
Measurements &
Bytes, packets, and timing statistics &
Latency, throughput, and signal values &
IP/TCP/UDP headers and flags \\

\rowcolor{gray!12}
$y$ &
Prediction label &
Traffic or anomaly labels &
Performance labels &
Domain \\

$D(T_i, S_j)$ &
Time-silo block &
Flow block &
Telemetry block &
Capture block \\

\bottomrule
\end{tabularx}
\end{table*}

\subsection{The Network Data Model}
\label{sec:data-model}

We observe that network data appears in many forms, from NetFlow records to telemetry records and packet captures (PCAPs).
Despite this diversity, the data share a common structure.
Each record couples metadata and measurements with the prediction objective of a downstream task, and each dataset is collected from multiple sources over multiple periods.
We therefore unify heterogeneous network data with a single model that decouples every record and organizes records along two axes, silos and epochs.
This model provides the common foundation for the design space in Section~\ref{sec:design-space}.

\begin{figure}[t]
\centering

\begin{minipage}[t]{0.505\linewidth}
\vspace{0pt}
\centering
\includegraphics[width=\linewidth]{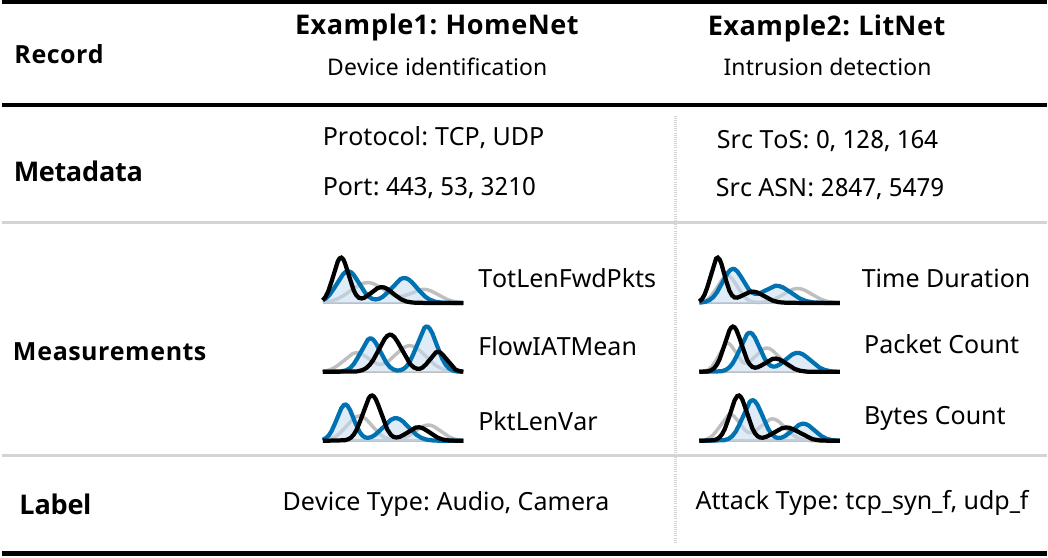}
\captionof{figure}{\textbf{Formalizing heterogeneous network records.} We represent diverse network records as metadata ($\recordattribute$), measurements ($\recordmeasurement$), and a label ($y$).}
\label{fig:placeholder}
\end{minipage}
\hfill
\begin{minipage}[t]{0.48\linewidth}
\vspace{0pt}
\centering
\includegraphics[width=0.95\linewidth]{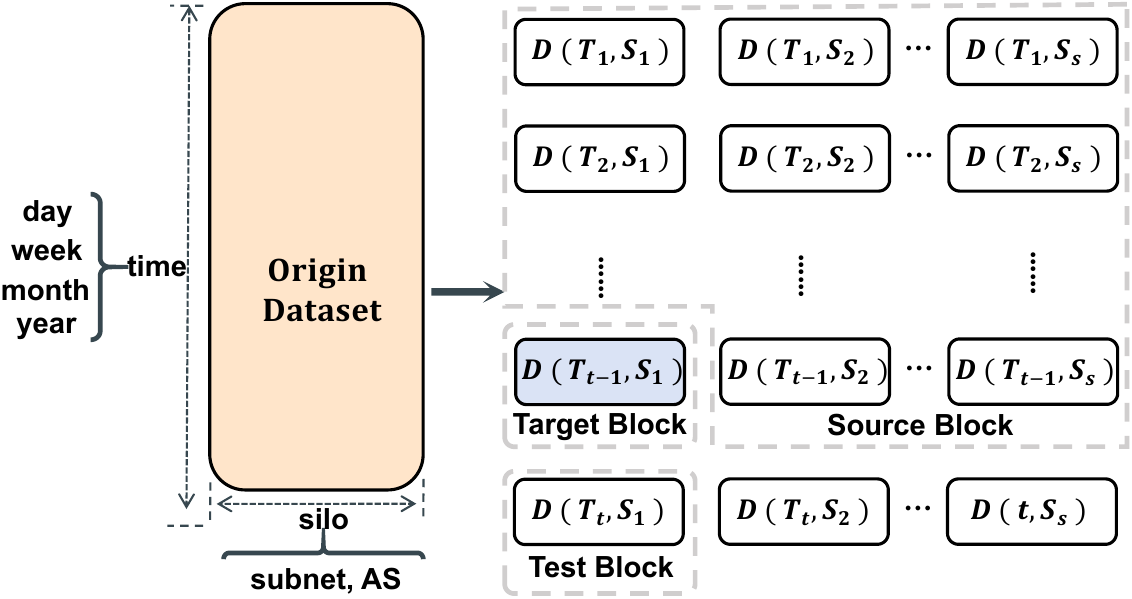}
\captionof{figure}{\textbf{Construction of time-silo blocks.} Each dataset is partitioned along epochs $T_i$ and silos $S_j$. The latest block $D(T_t, S_s)$ is the test block, the preceding block $D(T_{t-1}, S_s)$ is the target block, and all remaining blocks are source blocks.}
\label{fig:block-construction}
\end{minipage}
\end{figure}

\textbf{Records.}
Each record contains metadata $\recordattribute$, measurements
$\recordmeasurement$, and a label:
\[
r_j = (\recordattribute_j, \recordmeasurement_j, y_j).
\]
The metadata $\recordattribute_j$ describe context, such as device information, radio context, and location. 
The measurements $\recordmeasurement_j$ describe observed traffic and performance. 
The label $y_j$ denotes the prediction objective of the downstream task.

\textbf{Silos and epochs.}
A dataset is organized along silos $S_1, S_2, \ldots$ and epochs $T_1, T_2, \ldots$.
A silo $S_j$ is a natural source boundary of the network, such as an organization, a customer group, or a destination AS.
An epoch $T_i$ is a collection period.

\textbf{Time-Silo Blocks.}
A Time-Silo Block is the basic data unit of our analysis, and also a natural data unit of network data in practice\cite{tsareva2023decade,koumar2025cesnet,zhao2021fed,sarkar2024flgan}. %
The block $D(T_i, S_j)$ is the set of records collected from silo $S_j$ during epoch $T_i$, as illustrated in Figure~\ref{fig:block-construction}.
Depending on the dataset, the silo partition may be a network subset, a destination AS, a measurement location, or a continent.
Table~\ref{tab:data-model-types} instantiates this model for the three data types used in this SoK.

For each silo $S_s$, let $T_t$ denote the latest epoch.
The latest block $D(T_t, S_s)$ is the \emph{test block}.
It is used only for evaluation, as it reflects the most recent network conditions.
The preceding block $D(T_{t-1}, S_s)$ is the \emph{target block}.
It serves as the real training set of the downstream model and as the reference point for both axes of the design space in Section~\ref{sec:design-space}.
All other blocks, from earlier epochs of the same silo or from other silos, are \emph{source blocks} used to train generators.

\subsection{The Augmentation Strategy Taxonomy} %
\label{sec:design-space}

A synthesis strategy should answer two questions: where the training data for the generative models come from, and which part of the 
data distribution the model is intended to generate. 

\textbf{Data Source: the data on which the generator is trained.}
For $D(T_{t-1}, S_s)$, sources are \textsc{Self}, \textsc{Cross-Time}, and \textsc{Cross-Silo}.

\textsc{Self} trains the generator on the target block itself:
\[
\mathcal{S}_{\mathrm{self}}(T_{t-1}, S_s)
=
\{ D(T_{t-1}, S_s) \}.
\]
It tests whether synthetic data helps by adding more samples from the local training distribution.

\textsc{Cross-Time} trains the generator on historical blocks of the same silo:
\[
\mathcal{S}_{\mathrm{time}}(T_{t-1}, S_s)
=
\{ D(T_i, S_s) : i < t-1 \}.
\]

\textsc{Cross-Silo} augmentation is relevant to network data because network observations are naturally distributed across administrative and operational boundaries, including ISPs, enterprises, mobile operators, geographic regions, and access networks. 
Each silo captures only part of the diversity of devices, protocols, traffic loads, and network conditions.
\textsc{Cross-Silo} trains the generator on blocks of other silos from the same epoch:
\[
\mathcal{S}_{\mathrm{silo}}(T_{t-1}, S_s)
=
\{ D(T_{t-1}, S_j) : j \neq s \}.
\]

\newcommand{\mixadj}{\textsuperscript{$\triangle$}}
\newcommand{\srcadj}{\textsuperscript{$\dagger$}}
\newcommand{\fllocal}{\textsuperscript{$\ddagger$}}
\newcommand{\interp}{\textsuperscript{I}}

\renewcommand{\tabularxcolumn}[1]{>{\raggedright\arraybackslash}p{#1}}

\newcommand{\descH}[2]{%
\parbox[t]{\hsize}{\raggedright #2}%
}

\newlength{\lbwidth}

\newcommand{\litblockH}[3]{%
\setlength{\lbwidth}{\hsize}%
\begingroup
\setlength{\tabcolsep}{0pt}%
\setlength{\fboxsep}{2pt}%
\begin{tabular}[t]{@{}%
p{\dimexpr0.5\lbwidth-0.4pt\relax}%
|%
p{\dimexpr0.5\lbwidth\relax}%
@{}}
\colorbox{gray!12}{%
  \parbox[t]{%
    \dimexpr0.5\lbwidth-0.4pt-2\fboxsep\relax
  }{%
    \raggedright
    \textbf{Network}\newline
    #2%
  }%
}
&
\parbox[t]{\dimexpr0.5\lbwidth\relax}{%
  \raggedright
  \textbf{Other Domain}\newline
  #3%
}
\end{tabular}%
\endgroup
}

\begin{table*}[t]
\centering

\caption{\textbf{The synthetic augmentation strategy design space and prior work in network security and other domains.}
Cells pair Data Source rows with Generation Target columns; ``--'' means no known study.
}
\label{tab:combined-strategy-literature}

\scriptsize
\setlength{\tabcolsep}{4pt}
\renewcommand{\arraystretch}{1.3}

\renewcommand{\tabularxcolumn}[1]{>{\raggedright\arraybackslash}m{#1}}

\begin{tabularx}{\textwidth}{@{} c X X X @{}}
\toprule
&
\multicolumn{1}{c}{\textbf{\textsc{All}}}
&
\multicolumn{1}{c}{\textbf{\textsc{Rare}}}
&
\multicolumn{1}{c}{\textbf{\textsc{Mix}}}
\\
\midrule

\raisebox{-8pt}{\textbf{\textsc{Self}}}
&
\descH{16pt}{Generate the full distribution from the target block.}
\par\vspace{2pt}
\litblockH{40pt}
{\cite{zhang2024netdiff,rahman2024syn,zhou2026prvtel,
shukla2025enhancing,zingo2020can,dowoo2019pcapgan,
pandey2025mf,jiang2024netdiffusion,kotal2024kinetgan,
zhang2025packetdiff,chai2025spatio,li2024mobile,
qi2025denoising,liu2025poster,skocaj2024gumble}}
{\cite{bing2022conditional,yu2025diffat}}
&
\descH{16pt}{Generate samples from rare regions of the distribution from the target block.}
\par\vspace{2pt}
\litblockH{40pt}
{\cite{lin2020using,wang2020data,melicias2024gpt,
constantin2024exploring,wolf2024systematic,
jiang2024netdiffusion,kumar2023synthetic,shin2024data,
chu2023improving,hossain2025explainable,zhao2024enhancing,
bouzeraib2025enhancing,kostage2024enhancing,dina2022effect,
alabsi2023conditional,al2020learning,vu2017deep,
wang2019flowgan,liang2024encrypted,wang2020packetcgan,
wang2023study,han2021intrusion,liu2022intrusion,
vu2022deep,pavlik2023cyber,mwiga2026generative,
sarkar2024flgan,nguyen2026federated,zeng2024fga}}
{\cite{bing2022conditional,lee2025diverse}}
&
\descH{16pt}{Generate samples under mixed metadata conditions from the target block.}
\par\vspace{2pt}
\litblockH{40pt}
{--}
{\cite{chang2024quality}}
\\
\midrule

\raisebox{-2pt}{\textbf{\textsc{Cross-Time}}}
&
\descH{16pt}{Generate the full distribution from historical blocks of the same silo.}
\par\vspace{2pt}
\litblockH{15pt}
{\cite{horchulhack2022intrusion,lee2026scale}}
{\cite{chang2025coda,jin2024temporal}}
&
\descH{16pt}{Generate samples from rare regions of the distribution from historical blocks of the same silo.}
\par\vspace{2pt}
\litblockH{15pt}
{--}
{\cite{bernardo2020c,bernardo2021vfc,
fatlawi2023elastic,czarnowski2022impact}}
&
\descH{16pt}{Generate samples under mixed metadata conditions from historical blocks of the same silo.}
\par\vspace{2pt}
\litblockH{15pt}
{--}
{\cite{wu2019ace,marsden2022continual,
yu2021deeprepair,yang2024semantic}}
\\
\midrule

\raisebox{-3pt}{\textbf{\textsc{Cross-Silo}}}
&
\descH{16pt}{Generate the full distribution from blocks of other silos.}
\par\vspace{2pt}
\litblockH{24pt}
{--}
{\cite{orozco2026federated,lomurno2022sgde,
zhao2021fed,rasouli2020fedgan,
yonetani2019decentralized,behera2022fedsyn,
xin2020private,zhao2023vt,shankar2024silofuse,
zhang2022data,yuan2024generating}}
&
\descH{16pt}{Generate samples from rare regions of the distribution from blocks of other silos.}
\par\vspace{2pt}
\litblockH{24pt}
{--}
{\cite{lomurno2022sgde,zhao2025fedgen,
li2025graphfedmig}}
&
\descH{16pt}{Generate samples under mixed metadata conditions from blocks of other silos.}
\par\vspace{2pt}
\litblockH{24pt}
{--}
{\cite{chen2022style,wei2023text,
li2019domain,lee2022adas}}
\\
\bottomrule
\end{tabularx}

\vspace{-4pt}
\end{table*}

\textbf{Generation Target: what the synthetic data targets.}
Each source has three targets.

\textsc{All} intends to cover the full distribution of the target block.
It tests whether augmentation helps by increasing data volume and diversity from a
chosen source.

\textsc{Rare} targets low-frequency label regions $\rareclass$ of the
target block. For classification and anomaly detection, $\rareclass$
corresponds to low-frequency labels; for regression, we discretize the
label into bins over the target block and define $\rareclass$ over
low-frequency bins.

\textsc{Mix} targets metadata combinations that do not occur in the
target block. Candidate conditions recombine observed values of selected metadata $\unseenattr \subseteq \recordattribute$ across target-block records.

\textbf{Strategy Cells.}
We refer to each Data Source--Generation Target combination as a \emph{strategy cell}. The three Data Source and three Generation Target types define nine strategies in a $3\times3$ space.

\subsection{Systematization of Prior Work}%
\label{sec:prior-work}
We map prior work onto the nine strategies of our design space in this section.
We find that many of these strategies are well established in other domains, such as computer vision and natural language processing, but remain largely unexplored in the networking literature reviewed here.

\textbf{\textsc{Self} Data Source.}
The \textbf{\textsc{Self}--\textsc{All}} strategy trains a generator on the target block and samples from the full distribution.
Networking studies use synthetic data for tasks and applications such as intrusion detection~\cite{rahman2024syn,kotal2024kinetgan}, traffic anomaly classification~\cite{zingo2020can}, packet and flow trace synthesis~\cite{zhang2024netdiff,zhang2025packetdiff,dowoo2019pcapgan}, protocol-constrained traffic augmentation~\cite{jiang2024netdiffusion}, and privacy-preserving telemetry retention~\cite{zhou2026prvtel}.
The \textbf{\textsc{Self}--\textsc{Rare}} strategy uses conditional generation to synthesize the rare regions of the target distribution, such as minority and novel attack classes for intrusion detection \cite{melicias2024gpt,constantin2024exploring,kumar2023synthetic,chu2023improving,hossain2025explainable,zhao2024enhancing,bouzeraib2025enhancing,kostage2024enhancing,dina2022effect,alabsi2023conditional,han2021intrusion,liu2022intrusion,vu2022deep,sarkar2024flgan,nguyen2026federated,zeng2024fga,pavlik2023cyber}, minority anomaly classes for anomaly detection \cite{al2020learning,mwiga2026generative}, malicious classes for encrypted traffic classification \cite{wang2019flowgan,wang2020packetcgan,liang2024encrypted}, and underrepresented categories in general traffic classification \cite{wolf2024systematic,shin2024data,vu2017deep,wang2023study}.
The \textbf{\textsc{Self}--\textsc{Mix}} strategy uses a generator trained on the target block to produce samples under non-label metadata combinations absent from that block.
Several networking studies condition generation on metadata, such as flow statistics and service preferences for packet traces~\cite{zhang2025packetdiff}, urban knowledge graphs or mobility context for mobile traffic~\cite{chai2025spatio,liu2025poster}, and location and cell load for crowd-sensed measurements~\cite{skocaj2024gumble}.
However, metadata conditioning alone does not imply that generation explicitly targets combinations absent from the target block.
Related efforts to improve attribute coverage appear in other domains, including quality-diversity sampling for computer vision~\cite{chang2024quality} and HealthGen for clinical time series~\cite{bing2022conditional}.

\textbf{\textsc{Cross-Time} Data Source.}
The \textbf{\textsc{Cross-Time}--\textsc{All}} strategy trains a generator on a historical block of the same silo (e.g., a company) and generates the full distribution.
In networking, it adapts deployed detectors to drifting traffic \cite{horchulhack2022intrusion} and transfers detectors across time \cite{lee2026scale}.
Outside networking, CODA and CTOT extrapolate temporal trends to generate data for the future domain \cite{chang2025coda,jin2024temporal}.
Among the networking studies reviewed here, no study explicitly implements the \textbf{\textsc{Cross-Time}--\textsc{Rare}} strategy.
Data stream mining continuously generates minority-class samples from recent windows to balance classifiers under concept drift \cite{bernardo2020c,bernardo2021vfc}, and elastic-window or cluster-based methods select historical rare instances that match the current chunk for oversampling \cite{fatlawi2023elastic,czarnowski2022impact}.
Among the networking studies reviewed here, no study explicitly implements the \textbf{\textsc{Cross-Time}--\textsc{Mix}} strategy.
In computer vision, ACE transfers style statistics from historical environments to the current one \cite{wu2019ace}. This approach has been extended to continual adaptation \cite{marsden2022continual}, model repair \cite{yu2021deeprepair}, and adverse-weather segmentation \cite{yang2024semantic}.

\textbf{\textsc{Cross-Silo} Data Source.}
The \textbf{\textsc{Cross-Silo}--\textsc{All}} strategy trains generators on blocks from other silos and uses their full distribution to augment the target block.
Among the networking studies reviewed here, no study explicitly implements this strategy.
Outside networking, federated learning studies in other domains train generators over distributed silos, so that synthetic data can be shared in the place of raw data~\cite{zhao2021fed,rasouli2020fedgan,yonetani2019decentralized,behera2022fedsyn,xin2020private,lomurno2022sgde,zhao2023vt,shankar2024silofuse,zhang2022data,orozco2026federated}.
The \textbf{\textsc{Cross-Silo}--\textsc{Rare}} strategy generates the rare target regions observed in another silo to augment the target block.
Among the networking studies reviewed here, no study explicitly implements this strategy.
Federated IDS studies address attack scarcity~\cite{feng2025cgfl,duy2024fed,sarkar2024flgan,nguyen2026federated,zeng2024fga}.
When a client generates synthetic attacks solely from its target training block and uses them to augment that block, the source is \textsc{Self} rather than \textsc{Cross-Silo}.
Outside networking, federated studies generate minority-class samples for tabular fraud detection~\cite{zhao2025fedgen} and graph node classification~\cite{li2025graphfedmig}, and share generators across silos through generator pools~\cite{lomurno2022sgde}.
The \textbf{\textsc{Cross-Silo}--\textsc{Mix}} strategy uses a generator trained on blocks from other silos to produce samples under non-label metadata combinations absent from the target block.
Among the networking studies reviewed here, no study explicitly implements this strategy.
Outside networking, cross-domain augmentation studies transfer attributes from a source domain to enrich the target domain, including style transfer for named entity recognition~\cite{chen2022style} and multi-target semantic segmentation~\cite{lee2022adas}.
Note that the \textsc{Cross-Silo} strategies differ from federated learning as they typically exchanges model updates or parameters, whereas \textsc{Cross-Silo} augmentation shares generated data across operational boundaries.

\subsection{Research Gaps and Open Opportunities}
\label{subsec:gaps}
In our mapping of the networking studies reviewed here, prior work covers three of the nine strategy cells:
\textsc{Self--All}, \textsc{Self--Rare}, and
\textsc{Cross-Time--All}.
Related strategies exist in other domains, but gaps remain in networking.

First, the reviewed networking studies on \textsc{Cross-Time} reproduce the full historical distribution through \textsc{Cross-Time--All}.
They do not use historical blocks to generate rare labels or metadata combinations absent from the target block.
Thus, \textsc{Cross-Time--Rare} and \textsc{Cross-Time--Mix} are not represented in our mapping of the reviewed networking literature.
The core challenge is to preserve recurring or evolving behaviors while filtering obsolete patterns.
Solving it could move augmentation beyond historical replay and help models prepare for plausible future conditions.

Second, related cross-silo generation work focuses mainly on privacy-preserving data exchange rather than downstream augmentation utility.
Using synthetic data to replace unavailable raw records does not by itself establish whether adding data from another silo improves the target model.
This evaluation matters because external data can add useful variation or introduce environment-specific signals.
The key question is when \textsc{Cross-silo} synthesis improves downstream utility.

Finally, explicit \textsc{Mix} augmentation is not represented across the three data sources in our mapping of the reviewed networking literature.
Existing generators can condition on metadata, but this does not by itself establish that they deliberately fill combinations missing from the target block.
This task is difficult because protocols, device roles, and deployment settings constrain valid combinations.
Constraint-aware \textsc{Mix} generation could strengthen models before deployment by covering plausible, unobserved conditions without generating invalid traffic.

\section{Evaluation Framework and Setting} %
\label{sec:evaluation-pipeline}
This section describes the evaluation framework and the evaluation setting.
The framework measures every strategy of the design space through a four-stage pipeline.

\subsection{Evaluation Framework}
\begin{figure}[htbp]
  \centering
  \includegraphics[width=0.9\linewidth]{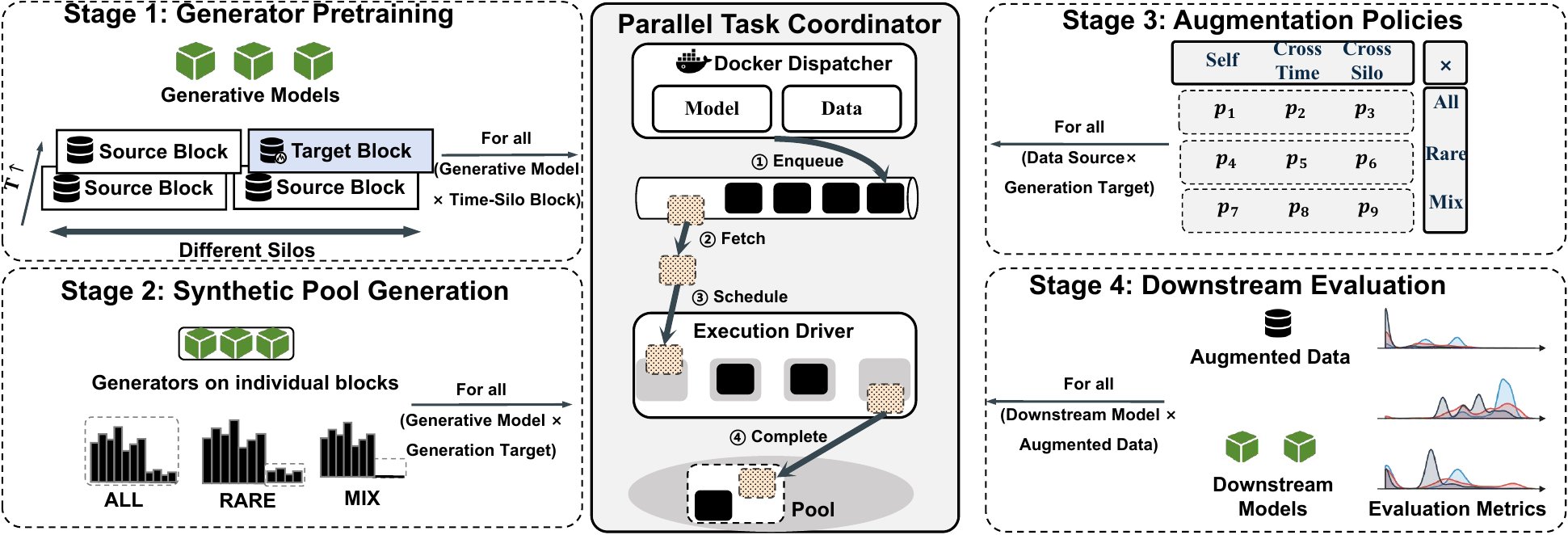}
    \caption{\textbf{Overview of the unified benchmark pipeline.}}
  \label{fig:framework-pipeline}
\end{figure}

The evaluation framework turns the Data Source--Generation Target design space of Section~\ref{sec:design-space} into a measurement instrument through a four-stage pipeline (Figure~\ref{fig:framework-pipeline}).
In Stage 1, every generative model is pretrained on every source block across epochs and silos.
In Stage 2, each trained generator produces one synthetic pool per Generation Target type (\textsc{All}, \textsc{Rare}, and \textsc{Mix}) at three augmentation amounts (5\%, 25\%, 50\%).
In Stage 3, the pools are combined with the target block under augmentation policies: a single-strategy policy assigns the entire budget to one cell of the design space, and a recipe-based policy splits the budget over the nine cells with weights $p_1,\ldots,p_9$.
In Stage 4, every augmented training set is paired with every downstream model of its dataset, and each model is evaluated on the test block.
The full specification of the four stages is provided in Appendix~\ref{app:pipeline}.

\subsection{Evaluation Setting} %
\label{sec:eval}
\label{sec:setup}

\begin{table}[htbp]
\centering
\caption{\textbf{Datasets in our evaluation.}
Time spans, silo definitions, and block partitions appear in
Table~\ref{tab:data-model-instantiation-full-in-appendix}.}
\label{tab:data-model-instantiation}

\scriptsize
\setlength{\tabcolsep}{2pt}
\renewcommand{\arraystretch}{1.18}

\renewcommand{\tabularxcolumn}[1]{%
>{\raggedright\arraybackslash}m{#1}%
}

\begin{tabularx}{\columnwidth}{@{}
>{\raggedright\arraybackslash}m{0.19\columnwidth}
>{\centering\arraybackslash}m{0.12\columnwidth}
>{\raggedright\arraybackslash}m{0.17\columnwidth}
>{\raggedright\arraybackslash}m{0.15\columnwidth}
>{\centering\arraybackslash}m{0.14\columnwidth}
>{\raggedright\arraybackslash}X@{}}
\toprule
\textbf{Dataset} &
\textbf{Data type} &
\textbf{Task} &
\textbf{Target} &
\textbf{Scale} &
\textbf{Models} \\
\midrule

\rowcolor{gray!12}
HomeNet-CIC1~\cite{rahman2025unsw} &
NetFlow &
Classification &
\texttt{Type} &
1M rows &
RF, XGB, LightGBM \\

HomeNet-CIC2~\cite{rahman2025unsw} &
NetFlow &
Classification &
\texttt{Type} &
708K rows &
RF, XGB, LightGBM \\

\rowcolor{gray!12}
HomeNet-Lab1~\cite{rahman2025unsw} &
NetFlow &
Classification &
\texttt{Type} &
38K rows &
RF, XGB, LightGBM \\

HomeNet-Lab2~\cite{rahman2025unsw} &
NetFlow &
Classification &
\texttt{Type} &
89K rows &
RF, XGB, LightGBM \\

\rowcolor{gray!12}
HomeNet-UNSW~\cite{rahman2025unsw} &
NetFlow &
Classification &
\texttt{Type} &
934K rows &
RF, XGB, LightGBM \\

LitNet~\cite{damasevicius2020litnet} &
NetFlow &
Anomaly detection &
\texttt{attack\_a} &
39.6M rows &
IForest, SGD-OCSVM \\

\rowcolor{gray!12}
DoNext~\cite{schippers2025donext} &
Telemetry &
Regression &
\texttt{min\_latency} &
4.37M rows &
RF, XGB \\

Speedtest~\cite{ookla2022speedtest} &
Telemetry &
Regression &
\texttt{avg\_lat\_ms} &
107.4M rows &
RF, XGB \\

\rowcolor{gray!12}
CipherSpectrum~\cite{wickramasinghe2025sok} &
PCAP &
Classification &
\texttt{Domain} &
41K files &
ET-BERT, YaTC \\

\bottomrule
\end{tabularx}

\vspace{-4pt}
\end{table}

\subsubsection{Datasets and downstream tasks} %
We prioritize datasets from the past five years to reflect current network workloads and contain sufficient, representative temporal and silo boundaries.
We evaluate NetFlow records, network telemetry records, and packet captures.

\textbf{NetFlow records.}
NetFlow records describe traffic at the flow level, combining header fields with aggregate statistics such as packet counts, byte counts, and durations.
For device identification, we use \textit{HomeNet}~\cite{rahman2025unsw}, a smart home traffic dataset collected from five subsets, namely CIC IoT Part 1, CIC IoT Part 2, Lab 1, Lab 2, and UNSW IoT Traces.
For anomaly detection, we use \textit{LitNet 2020}~\cite{damasevicius2020litnet}, collected from the Lithuanian national research and education network.

\textbf{Network telemetry records.} 
Network telemetry captures operational conditions and performance variations, providing valuable information for network monitoring and performance prediction.
For latency prediction, we use \textit{DoNext}~\cite{schippers2025donext}, a mobile network telemetry dataset for 4G and 5G analysis, and we remove active latency outcomes and telemetry metadata from the feature matrix to avoid label leakage.
For performance prediction, we use \textit{Speedtest by Ookla}~\cite{ookla2022speedtest}, which provides global fixed and mobile network performance telemetry aggregated to Web Mercator tiles.

\textbf{Packet captures.}
PCAP files preserve the packet-level structure of traffic, including header fields, packet sizes, and inter-packet timing.
For website fingerprinting, we use \textit{CipherSpectrum}~\cite{wickramasinghe2025sok}, which contains 41 classes of TLS capture files labeled by website domain.

\subsubsection{Generative models for network data.} %

We select the generators by architecture family so that the comparison covers the five main families. 

\textbf{Generative models for NetFlow and telemetry records.}
NetFlow records and telemetry records are tabular.
We use five generators for these tabular data.
Four are general tabular generators, one from each of four architecture families, and the fifth is NetShare, a GAN designed for flow-level traffic.
\textit{CTGAN}~\cite{xu2019modeling} is a GAN that models tabular data with mode-specific normalization.
\textit{TVAE}~\cite{xu2019modeling} is a variational autoencoder for tabular data.
\textit{TabSyn}~\cite{zhang2024mixed} is a diffusion model that generates tabular data in a latent space.
\textit{REaLTabFormer}~\cite{solatorio2023realtabformer} is an autoregressive transformer that generates tabular rows token by token.
\textit{NetShare}~\cite{yin2022practical} is a GAN designed for flow-level traffic that couples a time-series GAN with a fine-tuning stage.

\textbf{Generative models for PCAPs.}
We use two generators that represent the two main paradigms for packet-level generation.
\textit{NetDiffusion}~\cite{jiang2024netdiffusion} encodes packet headers as images and fine-tunes a diffusion model.
\textit{NetSSM}~\cite{chu2026netssm} generates byte-level header tokens with a state-space model.

\subsubsection{Downstream model selection}

We select downstream models using prior task evaluations and differences in how learners use the augmented data. For HomeNet, Random Forest achieved the highest accuracy among the models evaluated in the dataset study~\cite{rahman2025unsw}, making it an empirically motivated reference for device classification. We add XGBoost and LightGBM to compare randomized tree aggregation with gradient boosting~\cite{breiman2001random,chen2016xgboost,ke2017lightgbm}, testing whether augmentation benefits extend across these ensemble methods.

For LitNet~\cite{damasevicius2020litnet}, Isolation Forest and SGD-OCSVM fit our one-class detection setting: they support learning without labeled anomalies and contrast isolation-based scoring with a learned separating boundary~\cite{liu2008isolation,sklearn_sgdocsvm}. Their training methods also accommodate large sample counts. For telemetry regression, Random Forest and XGBoost model nonlinear feature relationships on DoNext~\cite{schippers2025donext}; we use the same pair on Speedtest~\cite{ookla2022speedtest} to keep learner choice consistent across telemetry datasets.

For CipherSpectrum, we retain ET-BERT and YaTC from the original evaluation~\cite{wickramasinghe2025sok}. Beyond their public implementations and prior performance evidence, they provide a representation contrast: ET-BERT uses token sequences, whereas YaTC organizes traffic into a matrix preserving packet boundaries. This pair tests whether synthetic-data benefits depend on packet representation.

\subsubsection{Metrics and task-specific improvements}
We use macro F1 for classification and domain classification, 
ROC AUC for one-class anomaly detection, 
and RMSE for regression. 

For classification, we compute
\[
\Delta F1 = 100(F1_a-F1_0).
\]

For anomaly detection, we compute
\[
\Delta AUC = 100(AUC_a-AUC_0).
\]

For regression, we compute the normalized RMSE improvement as
\[
\Delta RMSE_{\mathrm{norm}}
=
100\frac{RMSE_0-RMSE_a}
{\max(RMSE_0,RMSE_a)}.
\]

Thus, a positive value always indicates that augmentation improves the downstream task. Aggregation details are provided in Appendix~\ref{app:aggregation-details}.

\paragraph{Use of generative AI}
We used generative AI tools to polish parts of the manuscript, including improvements to grammar and spelling.

\begin{figure}[t]
\centering
\noindent
\makebox[\linewidth][c]{%
\begin{minipage}[t]{0.48\linewidth}
\vspace{0pt}
\centering

\captionof{table}{\textbf{Dataset-level augmentation behavior under
task-specific metrics}.}
\label{tab:dataset-level-augmentation-behavior}

\vspace{1mm}

\footnotesize
\setlength{\tabcolsep}{4pt}
\begin{tabular}{@{}lccc@{}}
\toprule
Dataset & Positive rate & Mean & Median \\
\midrule
\multicolumn{4}{@{}l}{\textit{Classification: $\Delta$ macro-F1 (pp)}} \\
\rowcolor{gray!12}
HomeNet-CIC1 & 80.7\% & $+1.89$ & $+1.26$ \\
HomeNet-CIC2 & 50.6\% & $+1.47$ & $+0.15$ \\
\rowcolor{gray!12}
HomeNet-Lab1 & 28.4\% & $-0.68$ & $-0.20$ \\
HomeNet-Lab2 & 59.3\% & $+2.07$ & $+2.41$ \\
\rowcolor{gray!12}
HomeNet-UNSW & 56.8\% & $-0.03$ & $+0.01$ \\
CipherSpectrum & 57.8\% & $+2.22$ & $+0.25$ \\
\midrule
\multicolumn{4}{@{}l}{\textit{Anomaly detection: $\Delta$ ROC-AUC (pp)}} \\
\rowcolor{gray!12}
LitNet & 47.2\% & $-2.11$ & $-0.21$ \\
\midrule
\multicolumn{4}{@{}l}{\textit{Regression: normalized RMSE improvement (\%)}} \\
Speedtest-50K & 50.7\% & $+0.03$ & $+0.01$ \\
\rowcolor{gray!12}
DoNext & 9.3\% & $-6.77$ & $-3.71$ \\
\bottomrule
\end{tabular}
\end{minipage}%
\hfill
\begin{minipage}[t]{0.48\linewidth}
\vspace{0pt}
\centering

\includegraphics[width=\linewidth]{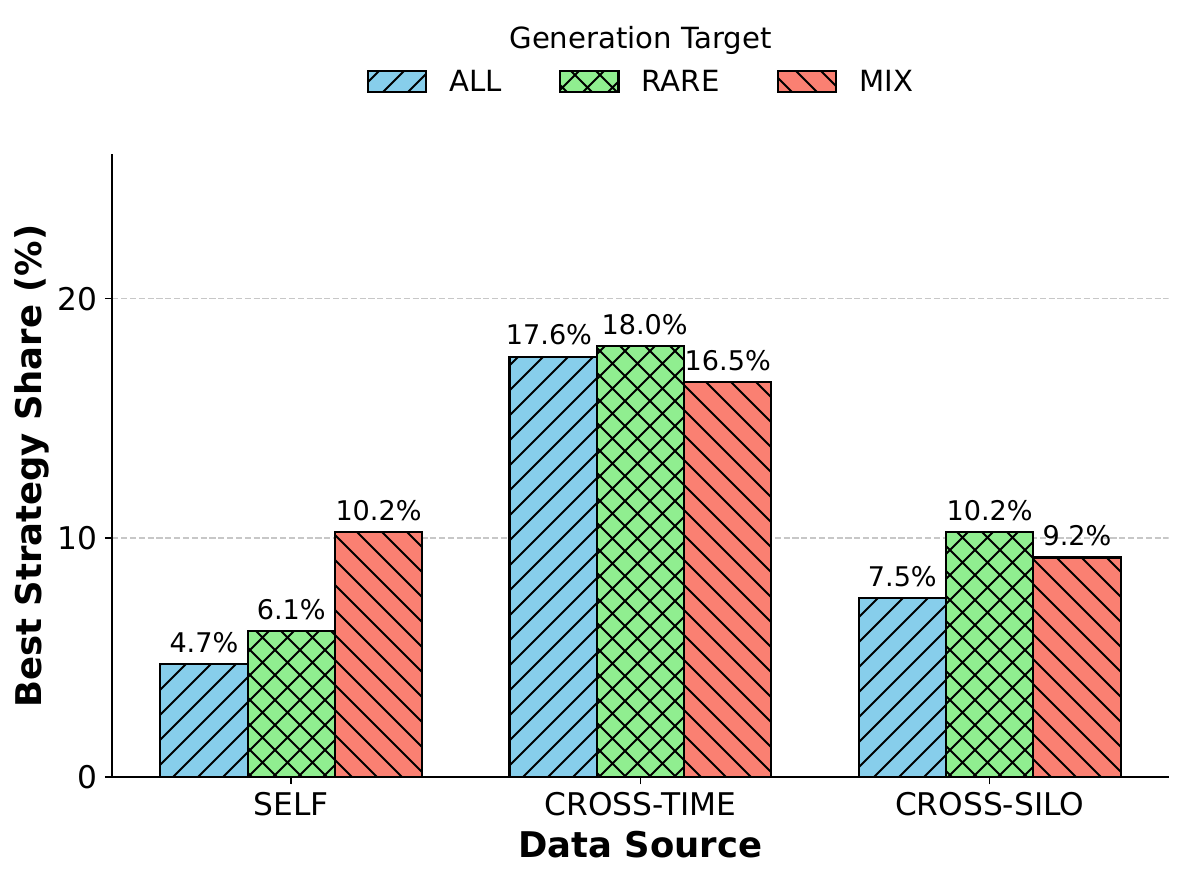}

\captionof{figure}{\textbf{Best strategy rate for each strategy.}
For each evaluation setting, the best strategies are those with
the highest task-specific improvement among all single strategies.
}
\label{fig:win-rate}

\end{minipage}%
}
\end{figure}

\section{RQ1: Which Synthetic Augmentation Strategy is the Most Effective?} %
\label{sec:rq1}

We first test whether any strategy in the design space wins consistently across datasets.  
Although no strategy is globally best, the Data Source and  Generation Target axes each have a better choice under different conditions, and we give the corresponding recommendations. 
Finally, we compare the utility of synthetic data with that of real data.

\subsection{Is There a Globally Best Strategy?}
\label{sec:rq1-global}

\begin{findingbox}
\textbf{Finding 1: Synthetic augmentation does not have a universally effective strategy; its effectiveness depends on the data context.}
\end{findingbox}

\begin{figure*}[t]
  \centering
  \includegraphics[width=\textwidth]{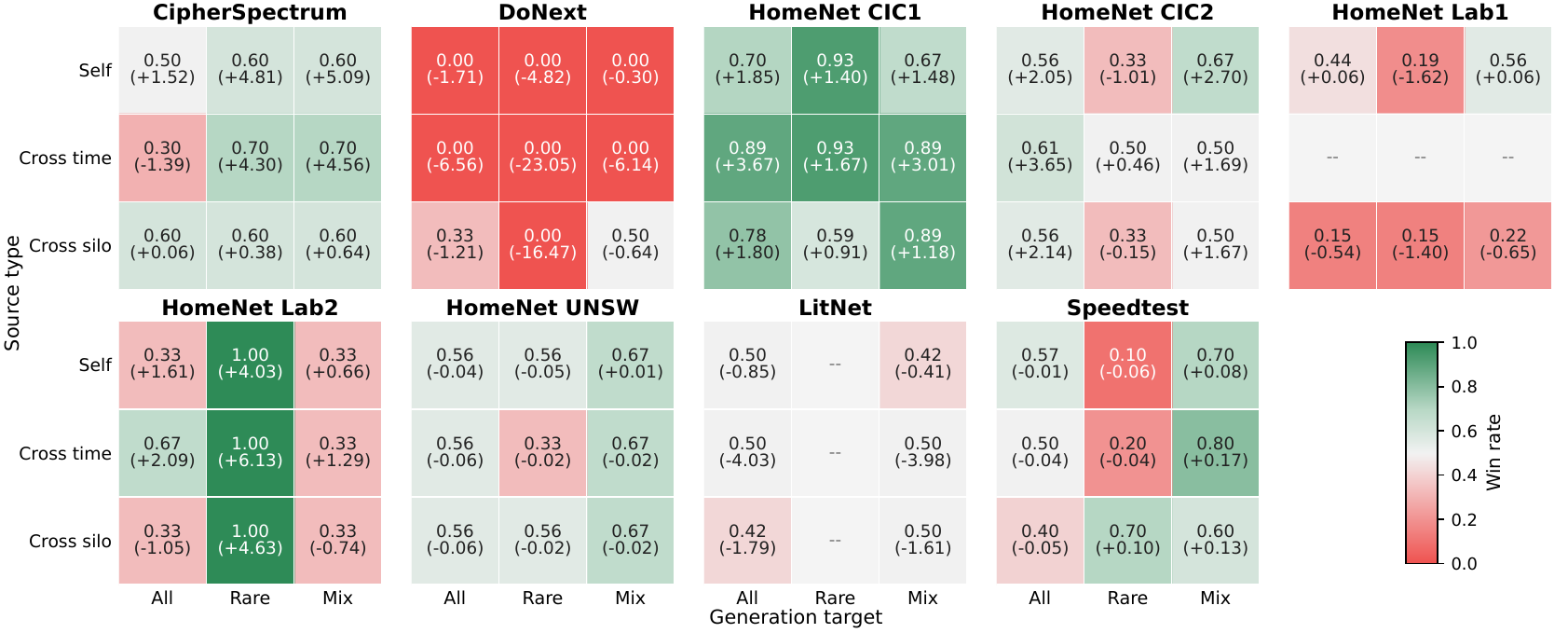}
  \caption{\textbf{Positive rate and mean improvement across the design space.}
  Rows correspond to Data Sources and columns to
  Generation Targets.
  Classification and anomaly detection use changes in macro-F1 and ROC-AUC, respectively, in percentage points.
  Regression uses normalized RMSE improvement (\%).}
  \label{fig:rq1_source_target_heatmap}
  \vspace{-12pt}
\end{figure*}

\textbf{Whether synthetic augmentation helps depends on the dataset.}
Table~\ref{tab:dataset-level-augmentation-behavior} summarizes this dataset-level behavior.
On HomeNet-CIC1, 80.7\% of the averaged strategy results improve, with a median macro-F1 gain of $1.26$ percentage points.
On HomeNet-Lab2, the corresponding values are 59.3\% and
$2.41$ percentage points.
Three datasets are condition-dependent. %
On CipherSpectrum, HomeNet-CIC2, and LitNet, around half of the results improve.
The median changes are $+0.25$ and $+0.15$ macro-F1 percentage points on CipherSpectrum and HomeNet-CIC2, respectively, and $-0.21$ ROC-AUC percentage points on LitNet.
The mean changes reach $+2.22$ macro-F1 points on CipherSpectrum and $-2.11$ ROC-AUC points on LitNet.
On HomeNet-UNSW and Speedtest-50K, synthetic data has almost no effect.
On HomeNet-UNSW, the median macro-F1 change is $+0.01$ percentage points and the mean is $-0.03$ points.
On Speedtest-50K, the median normalized RMSE improvement is $+0.01\%$ and the mean is $+0.03\%$.
On HomeNet-Lab1, only 28.4\% of the averaged strategy results improve, with a median macro-F1 change of $-0.20$ percentage points.
On DoNext, only 9.3\% improve, with a median normalized RMSE improvement of $-3.71\%$.

Figure~\ref{fig:win-rate} compares the nine strategies within each
complete context using task-specific improvement.
\textsc{Cross-Time}--\textsc{Rare} has the largest share of best-strategy credit at 18.0\%, followed by \textsc{Cross-Time}--\textsc{All} at 17.6\% and \textsc{Cross-Time}--\textsc{Mix} at 16.5\%.
The best strategy therefore varies across contexts.
Figure~\ref{fig:rq1_source_target_heatmap} shows the positive rate and mean task-specific improvement of each strategy on each dataset.
For example, \textsc{Cross-Time}--\textsc{Rare} yields a mean macro-F1 gain of $6.13$ percentage points on HomeNet-Lab2 but a mean normalized RMSE improvement of $-23.05\%$ on DoNext.

\begin{table}[t]
\centering

\begin{minipage}[t]{0.49\linewidth}
\vspace{0pt}
\centering

\captionof{table}{\textbf{Augmentation by Data Source.}
}
\label{tab:source-level-behavior}

\vspace{1mm}

\footnotesize
\setlength{\tabcolsep}{3pt}
\renewcommand{\arraystretch}{1.12}
\begin{tabular}{@{}lccc@{}}
\toprule
Data Source & Positive rate & Mean & Range \\
\midrule
\multicolumn{4}{@{}l}{\textit{Classification: $\Delta$ macro-F1 (pp)}} \\
\rowcolor{gray!12}
\textsc{Self} & 56.7\% & $+1.08$ & $[-5.37, +21.02]$ \\
\textsc{Cross-Time} & 68.9\% & $+2.23$ & $[-15.39, +18.80]$ \\
\rowcolor{gray!12}
\textsc{Cross-Silo} & 49.7\% & $+0.45$ & $[-5.05, +7.71]$ \\
\midrule
\multicolumn{4}{@{}l}{\textit{Anomaly detection: $\Delta$ ROC-AUC (pp)}} \\
\rowcolor{gray!12}
\textsc{Self} & 45.8\% & $-0.63$ & $[-7.28, +3.69]$ \\
\textsc{Cross-Time} & 50.0\% & $-4.01$ & $[-14.67, +4.09]$ \\
\rowcolor{gray!12}
\textsc{Cross-Silo} & 45.8\% & $-1.70$ & $[-6.47, +3.64]$ \\
\midrule
\multicolumn{4}{@{}l}{\textit{Regression: normalized RMSE improvement (\%)}} \\
\rowcolor{gray!12}
\textsc{Self} & 38.0\% & $-0.38$ & $[-6.43, +0.46]$ \\
\textsc{Cross-Time} & 41.7\% & $-1.96$ & $[-23.94, +0.70]$ \\
\rowcolor{gray!12}
\textsc{Cross-Silo} & 51.9\% & $-0.97$ & $[-16.71, +0.55]$ \\
\bottomrule
\end{tabular}

\end{minipage}
\hfill
\begin{minipage}[t]{0.49\linewidth}
\vspace{0pt}
\centering

\captionof{table}{\textbf{Augmentation by Generation Target.}
}
\label{tab:coverage-level-behavior}

\vspace{1mm}

\footnotesize
\setlength{\tabcolsep}{3pt}
\renewcommand{\arraystretch}{1.12}
\begin{tabular}{@{}lccc@{}}
\toprule
Generation Target & Positive rate & Mean & Range \\
\midrule
\multicolumn{4}{@{}l}{\textit{Classification: $\Delta$ macro-F1 (pp)}} \\
\rowcolor{gray!12}
\textsc{All} & 55.7\% & $+1.28$ & $[-15.39, +14.40]$ \\
\textsc{Rare} & 56.8\% & $+0.88$ & $[-5.41, +20.41]$ \\
\rowcolor{gray!12}
\textsc{Mix} & 59.7\% & $+1.32$ & $[-3.80, +21.02]$ \\
\midrule
\multicolumn{4}{@{}l}{\textit{Anomaly detection: $\Delta$ ROC-AUC (pp)}} \\
\rowcolor{gray!12}
\textsc{All} & 47.2\% & $-2.22$ & $[-14.57, +3.79]$ \\
\textsc{Rare} & -- & -- & -- \\
\rowcolor{gray!12}
\textsc{Mix} & 47.2\% & $-2.00$ & $[-14.67, +4.09]$ \\
\midrule
\multicolumn{4}{@{}l}{\textit{Regression: normalized RMSE improvement (\%)}} \\
\rowcolor{gray!12}
\textsc{All} & 42.6\% & $-0.55$ & $[-9.18, +0.56]$ \\
\textsc{Rare} & 27.8\% & $-2.46$ & $[-23.94, +0.44]$ \\
\rowcolor{gray!12}
\textsc{Mix} & 61.1\% & $-0.29$ & $[-8.08, +0.70]$ \\
\bottomrule
\end{tabular}

\end{minipage}

\par\vspace{-4pt}
\end{table}

\Needspace{7\baselineskip}
\subsection{Selecting the Data Source}
\label{sec:rq1-source}

\begin{findingbox}
\textbf{Finding 2: Data Source selection depends on whether the priority is increasing gains or limiting losses. \textsc{Cross-Time} provides the largest average classification gain, while \textsc{Self} has the smallest average losses in anomaly detection and regression.}
\end{findingbox}

Table~\ref{tab:source-level-behavior} summarizes the averaged improvements for each data source within each task category.

\paragraph{\textsc{Cross-Time} combines classification gains with large observed losses.}
\textsc{Cross-Time} has the largest mean macro-F1 improvement of
$+2.23$ percentage points and the highest classification positive rate of 68.9\%.
Its observed range is also the widest in every task category.
The minimum scores are $-15.39$ macro-F1 points, $-14.67$ ROC-AUC
points, and $-23.94\%$ normalized RMSE improvement.
Thus, favorable mean classification gains coexist with substantial losses in some contexts.

\paragraph{\textsc{Self} has smaller average losses in anomaly detection and regression.}
For these two tasks, all sources have negative mean improvements.
\textsc{Self} has the least negative means of $-0.63$ ROC-AUC points
and $-0.38\%$ normalized RMSE improvement.
It also has the narrowest observed regression range.
These results favor \textsc{Self} when comparing average losses in
these evaluations, but do not establish that local augmentation
improves performance on average.

\paragraph{\textsc{Cross-Silo} has narrower observed ranges in classification and anomaly detection.}
Its scores range from $-5.05$ to $+7.71$ macro-F1 points and from
$-6.47$ to $+3.64$ ROC-AUC points.
These ranges combine less severe negative extremes with smaller
positive extremes, without the best mean improvement in either task.
For regression, \textsc{Cross-Silo} has the highest positive rate
of 51.9\%, but its mean improvement remains negative at $-0.97\%$.

Historical and external data may supply useful patterns absent from
local training data, but may also introduce relationships that do
not transfer to the target block.
Local generation avoids changing the time period or silo, but limited coverage and generation errors can still harm performance.

\subsection{Selecting the Generation Target}
\label{sec:rq1-coverage}

\begin{findingbox}
\textbf{Finding 3: Generation Target selection requires balancing gain and reliability; \textsc{Mix} is the most reliable default, while \textsc{Rare} offers high-risk, high-reward augmentation.}
\end{findingbox}

The Generation Target specifies which part of the distribution the generator synthesizes: \textsc{All}, \textsc{Rare}, or \textsc{Mix}. 
Table~\ref{tab:coverage-level-behavior} summarizes the Generation Target-level behavior. 
For classification, \textsc{Mix} has a positive rate of 59.7\%, compared with 55.7\% for \textsc{All} and 56.8\% for \textsc{Rare}.
Their mean macro-F1 improvements are $+1.32$, $+1.28$, and $+0.88$ percentage points, respectively.
For regression, \textsc{Mix} has the highest positive rate of 61.1\%, but its mean normalized RMSE improvement remains negative at $-0.29\%$.
For anomaly detection, \textsc{Mix} and \textsc{All} both have a positive rate of 47.2\%, with mean ROC-AUC changes of $-2.00$ and $-2.22$ percentage points, respectively.

\paragraph{\textsc{All} brings classification gains but does not improve every task on average.}
\textsc{All} requires the generator to reproduce the full training distribution.
The generator can draw on training support across the full distribution,
which may help it reproduce commonly observed patterns.
Its mean macro-F1 gain is $+1.28$ percentage points, close to the reported $+1.32$ points for \textsc{Mix}.
Its mean improvements are $-2.22$ ROC-AUC points for anomaly detection and $-0.55\%$ normalized RMSE improvement for regression.

\begin{figure}
  \centering
  \includegraphics[width=0.65\linewidth]{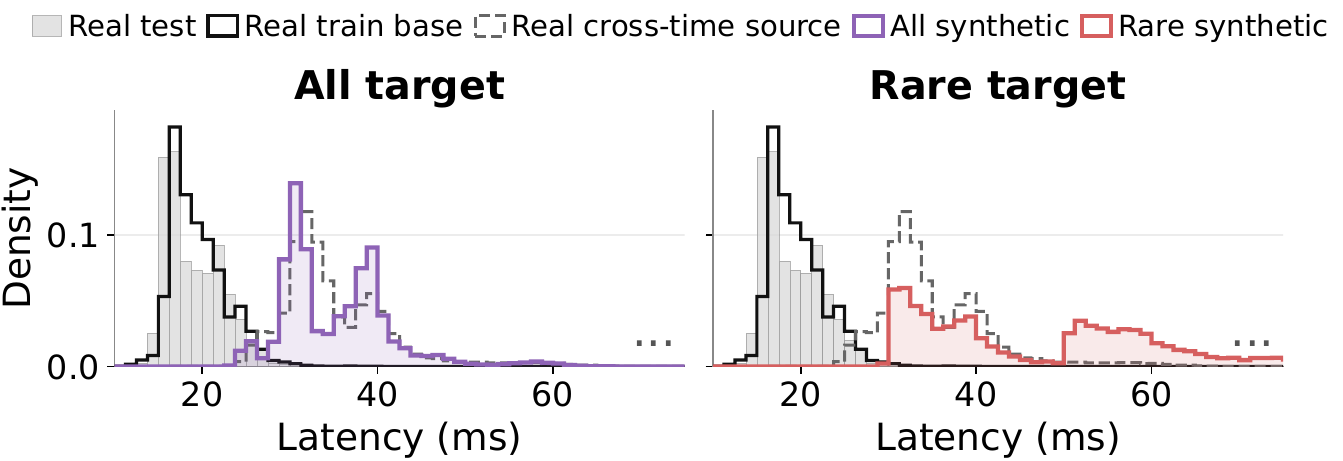}
  \caption{\textbf{All and Rare Generation Target comparison on DoNext.} In the left panel, \textsc{All} samples from CTGAN follow the shifted \textsc{Cross-Time} source distribution. In the right panel, pooled \textsc{Rare} samples shift toward a higher-latency tail than the test block.}
  \label{fig:rq1_donext_generation_target_failure}
  \vspace{-12pt}
\end{figure} %

\paragraph{\textsc{Rare} can yield large classification gains but has the largest observed regression losses.}
\textsc{Rare} requires the generator to synthesize the minority-label region, where the generator has the least training data. 
The risk of \textsc{Rare} augmentation has two parts. First, the generator uses few rare samples during training, so the quality of the synthesized rare samples is low. 
Second, whether the injected rare region matches the test data cannot be confirmed before augmentation. 
Using a mismatched region directly harms the downstream model, as shown in Figure~\ref{fig:rq1_donext_generation_target_failure}. 
For classification, \textsc{Rare} has a mean macro-F1 gain of $+0.88$ percentage points, with scores ranging from $-5.41$ to $+20.41$ points.
For regression, its mean normalized RMSE improvement is $-2.46\%$, the lowest among the three Generation Targets, and its most negative observed score is $-23.94\%$.
Therefore, \textsc{Rare} augmentation should undergo sample quality checks and downstream validation before adoption.

\paragraph{\textsc{Mix} has the highest positive rates for classification and regression.}
\textsc{Mix} requires the generator to recombine observed metadata field values into combinations that are absent from the original data. 
The generator has enough training data for every individual field value, and only the combination is new, so the quality of the synthesized samples is better than that of \textsc{Rare} samples. 
For classification, \textsc{Mix} has a positive rate of 59.7\% and a mean macro-F1 gain of $+1.32$ percentage points.
For regression, its positive rate is 61.1\%, but its mean normalized RMSE improvement remains negative at $-0.29\%$.
Its mean ROC-AUC change for anomaly detection is also negative at $-2.00$ points.
These are the smallest mean losses among the available targets for anomaly detection and regression.
Therefore, \textsc{Mix} is a good default Generation Target.

\begin{table*}[t]
\centering

\begin{minipage}[t]{0.48\textwidth}
\vspace{0pt}
\centering

\captionof{table}{\textbf{Single-strategy synthetic augmentation
compared with matched real-block augmentation under task-specific metrics.}
Each matched candidate pair receives equal weight within its task group.
``Syn. $>$ real'' is the percentage of pairs in which synthetic augmentation outperforms real-block augmentation.
Syn. and Real report mean improvements over the no-augmentation baseline.
Gap is their mean paired difference.
}
\label{tab:single-vs-real}

\begingroup

\scriptsize
\setlength{\tabcolsep}{2pt}
\renewcommand{\arraystretch}{1.12}

\begin{tabularx}{\linewidth}{@{}
l
c
*{4}{>{\centering\arraybackslash}X}
@{}}
\toprule
\multirow{2}{*}{Source} &
\multirow{2}{*}{Target} &
\multirow{2}{*}{\shortstack{Syn.\\$>$ real}} &
\multicolumn{3}{c}{Mean improvement} \\
\cmidrule(lr){4-6}
& & & Syn. & Real & Gap \\
\midrule

\multicolumn{6}{@{}l}{
\textit{Classification: $\Delta$ macro-F1 (pp)}
} \\

\rowcolor{gray!12}
\textsc{Cross-Time} & \textsc{All}
& 37.6\% & $+2.93$ & $+5.70$ & $-2.77$ \\

\textsc{Cross-Time} & \textsc{Rare}
& 30.9\% & $+2.05$ & $+5.70$ & $-3.65$ \\

\rowcolor{gray!12}
\textsc{Cross-Time} & \textsc{Mix}
& 32.0\% & $+2.02$ & $+5.70$ & $-3.68$ \\

\textsc{Cross-Silo} & \textsc{All}
& 52.9\% & $+0.69$ & $+0.22$ & $+0.48$ \\

\rowcolor{gray!12}
\textsc{Cross-Silo} & \textsc{Rare}
& 49.4\% & $+0.20$ & $+0.24$ & $-0.04$ \\

\textsc{Cross-Silo} & \textsc{Mix}
& 51.3\% & $+0.42$ & $+0.22$ & $+0.20$ \\

\midrule
\multicolumn{6}{@{}l}{
\textit{Anomaly detection: $\Delta$ ROC-AUC (pp)}
} \\

\rowcolor{gray!12}
\textsc{Cross-Time} & \textsc{All}
& 63.8\% & $-4.03$ & $-6.74$ & $+2.70$ \\

\textsc{Cross-Time} & \textsc{Rare}
& -- & -- & -- & -- \\

\rowcolor{gray!12}
\textsc{Cross-Time} & \textsc{Mix}
& 69.2\% & $-3.98$ & $-6.74$ & $+2.75$ \\

\textsc{Cross-Silo} & \textsc{All}
& 77.5\% & $-1.79$ & $-7.24$ & $+5.45$ \\

\rowcolor{gray!12}
\textsc{Cross-Silo} & \textsc{Rare}
& -- & -- & -- & -- \\

\textsc{Cross-Silo} & \textsc{Mix}
& 76.3\% & $-1.61$ & $-7.24$ & $+5.63$ \\

\midrule
\multicolumn{6}{@{}l}{
\textit{Regression: normalized RMSE improvement (\%)}
} \\

\rowcolor{gray!12}
\textsc{Cross-Time} & \textsc{All}
& 36.4\% & $-0.04$ & $+0.21$ & $-0.25$ \\

\textsc{Cross-Time} & \textsc{Rare}
& 37.6\% & $-0.04$ & $+0.21$ & $-0.25$ \\

\rowcolor{gray!12}
\textsc{Cross-Time} & \textsc{Mix}
& 45.2\% & $+0.17$ & $+0.21$ & $-0.04$ \\

\textsc{Cross-Silo} & \textsc{All}
& 59.6\% & $-0.05$ & $-0.17$ & $+0.12$ \\

\rowcolor{gray!12}
\textsc{Cross-Silo} & \textsc{Rare}
& 67.2\% & $+0.10$ & $-0.17$ & $+0.27$ \\

\textsc{Cross-Silo} & \textsc{Mix}
& 68.4\% & $+0.13$ & $-0.17$ & $+0.30$ \\

\bottomrule
\end{tabularx}
\par
\endgroup

\end{minipage}\hfill%
\begin{minipage}[t]{0.49\textwidth}
\vspace{0pt}
\centering

\captionof{table}{\textbf{Recipe search results.}
Selection and Weights denote candidate selection and optimization. 
}
\label{tab:recipe-merged}

\begingroup
\scriptsize
\setlength{\tabcolsep}{2pt}
\renewcommand{\arraystretch}{1.12}

\begin{tabularx}{\linewidth}{@{}
l
l
*{4}{>{\centering\arraybackslash}X}
@{}}
\toprule
Selection &
Weights &
Mean &
\shortstack{Positive\\rate} &
\shortstack{$>$ Best\\real} &
\shortstack{$>$ Best\\single} \\
\midrule

\multicolumn{6}{@{}l}{
\textit{Classification: $\Delta$ macro-F1 (pp)}
} \\

\rowcolor{gray!12}
Oracle & Oracle
& $+8.52$ & 96.7\% & 66.7\% & 73.3\% \\

Oracle & Practical
& $+2.51$ & 73.3\% & 23.3\% & 6.7\% \\

\rowcolor{gray!12}
Practical & Oracle
& $+6.90$ & 93.3\% & 60.0\% & 43.3\% \\

Practical & Practical
& $+0.72$ & 40.0\% & 3.3\% & 0.0\% \\

\midrule
\multicolumn{6}{@{}l}{
\textit{Anomaly detection: $\Delta$ ROC-AUC (pp)}
} \\

\rowcolor{gray!12}
Oracle & Oracle
& $+9.18$ & 100.0\% & 100.0\% & 75.0\% \\

Oracle & Practical
& $+0.64$ & 75.0\% & 50.0\% & 0.0\% \\

\rowcolor{gray!12}
Practical & Oracle
& $+5.27$ & 75.0\% & 75.0\% & 50.0\% \\

Practical & Practical
& $-2.97$ & 50.0\% & 50.0\% & 0.0\% \\

\midrule
\multicolumn{6}{@{}l}{
\textit{Regression: normalized RMSE improvement (\%)}
} \\

\rowcolor{gray!12}
Oracle & Oracle
& $+1.80$ & 100.0\% & 75.0\% & 100.0\% \\

Oracle & Practical
& $+0.40$ & 100.0\% & 33.3\% & 8.3\% \\

\rowcolor{gray!12}
Practical & Oracle
& $+1.26$ & 100.0\% & 58.3\% & 75.0\% \\

Practical & Practical
& $+0.17$ & 66.7\% & 25.0\% & 0.0\% \\

\bottomrule
\end{tabularx}
\par
\endgroup

\vspace{1em}

\includegraphics[
width=\linewidth
]{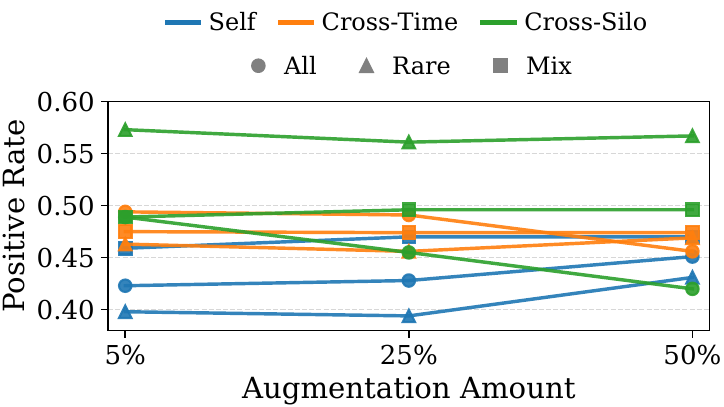}
\par

\captionof{figure}{\textbf{Positive Rate across amounts.}}
\label{fig:amout-sensitivity}

\end{minipage}
\par\vspace{-4pt}
\end{table*}

\begin{figure*}[t]
\centering

\begin{minipage}[t]{0.49\textwidth}
\vspace{0pt}
\centering
\includegraphics[width=\linewidth]{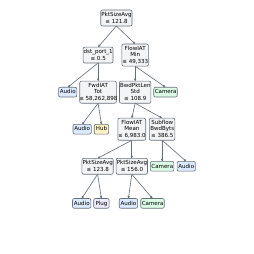}
\caption{\textbf{TRUSTEE explanation for XGBoost on HomeNet-CIC2 with helpful synthetic augmentation} (depth 5; 10 leaves).}
\label{fig:trustee-helpful}
\end{minipage}
\hfill
\begin{minipage}[t]{0.49\textwidth}
\vspace{0pt}
\centering
\includegraphics[width=\linewidth]{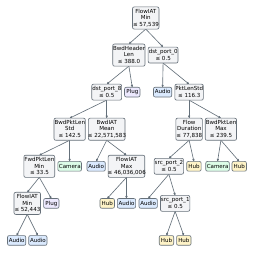}
\caption{\textbf{TRUSTEE explanation of XGBoost augmented with harmful synthetic data on HomeNet-CIC2} (depth: 6; leaves: 15).}
\label{fig:trustee-harmful}
\end{minipage}

\end{figure*}

\begin{figure*}[t]
\centering

\begin{minipage}[t]{0.49\textwidth}
\vspace{0pt}
\centering

\includegraphics[width=\linewidth]
{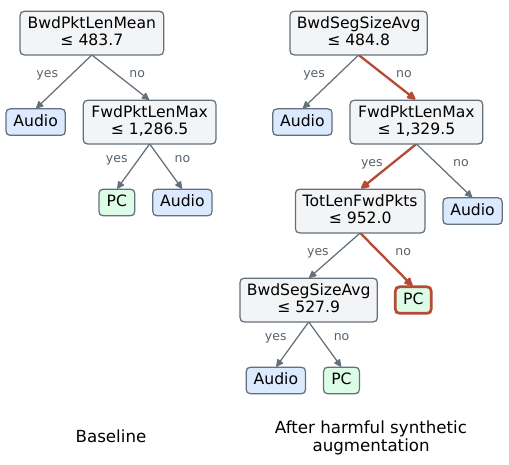}

\captionof{figure}{\textbf{TRUSTEE explanations of XGBoost on HomeNet-Lab1 before (left) and after (right) harmful synthetic augmentation using TVAE.}
}
\label{fig:trustee-baseline-vs-harmful}

\end{minipage}
\hfill
\begin{minipage}[t]{0.49\textwidth}
\vspace{0pt}
\centering

\captionof{table}{\textbf{TRUSTEE tree complexity for beneficial
and harmful synthetic augmentation.}
Entries report mean leaf counts and depths of selected
explanation trees. HomeNet averages five cases per group and
downstream model, one from each subdataset; Speedtest and DoNext
each contain one case per group and model.
These are descriptive comparisons of selected cases,
not all synthetic pools.}
\label{tab:trustee-tree-complexity}

\scriptsize
\setlength{\tabcolsep}{2pt}
\renewcommand{\arraystretch}{1.15}

\begin{tabularx}{\linewidth}{@{}
l
l
*{4}{>{\centering\arraybackslash}X}
@{}}
\toprule
& & \multicolumn{2}{c}{Mean leaves}
& \multicolumn{2}{c}{Mean depth} \\
\cmidrule(lr){3-4}\cmidrule(lr){5-6}
Dataset & Model &
Beneficial & Harmful &
Beneficial & Harmful \\
\midrule

HomeNet & LightGBM
& 39.2 & 149.0 & 8.8 & 13.0 \\

& RF
& 46.8 & 53.6 & 9.4 & 10.2 \\

& XGBoost
& 43.2 & 73.2 & 9.2 & 12.8 \\

\midrule
Speedtest & RF
& 1368.0 & 1381.0 & 28.0 & 29.0 \\

& XGBoost
& 1347.0 & 1362.0 & 27.0 & 30.0 \\

\midrule
DoNext & RF
& 1336.0 & 1259.0 & 24.0 & 25.0 \\

& XGBoost
& 1276.0 & 1194.0 & 24.0 & 23.0 \\

\bottomrule
\end{tabularx}

\end{minipage}

\end{figure*}

\subsection{Interpreting Augmentation through Explainable AI}
\label{sec:augmentation-interpretability}

To examine how synthetic augmentation changes downstream decisions,
we use TRUSTEE~\cite{jacobs2022ai} to extract decision-tree explanations that approximate trained models' predictions.
We use these explanations to examine associations between augmentation outcomes and decision complexity.

Table~\ref{tab:trustee-tree-complexity} shows that harmful augmentation produces more complex explanations on average across the selected HomeNet cases.
This pattern holds for LightGBM, RF, and XGBoost, with harmful cases having both more leaves and greater depth.
Figures~\ref{fig:trustee-helpful} and~\ref{fig:trustee-harmful} illustrate this pattern on HomeNet-CIC2 under the same real training and test blocks and augmentation amount.
The harmful case requires more splits in the displayed explanation and achieves lower macro-F1.

One possible explanation is that harmful synthetic data introduce feature--label relationships that do not hold in real traffic.
Fitting these relationships may lead the downstream model to form additional decision regions that capture synthetic artifacts, increasing the risk of overfitting.
Beneficial synthetic data may instead provide additional support for useful distinctions, allowing the model to fit real traffic patterns more reliably.
Figure~\ref{fig:trustee-baseline-vs-harmful} provides an example of the harmful outcome.
After TVAE augmentation on HomeNet-Lab1, the highlighted region changes from Audio to PC in the explanations.
Most Audio test samples in this region also change from correct to incorrect predictions in the downstream model.
This observation connects the changed decision region to errors on real traffic, although it does not establish overfitting as their cause.

The relationship between complexity and performance is less consistent on DoNext.
Harmful cases have fewer leaves for both models, while their depth is greater for RF and lower for XGBoost.
Harmful augmentation may therefore also weaken useful distinctions rather than introduce additional ones.
For example, synthetic data that fail to preserve relationships between telemetry features and latency may encourage the model to fit a simpler relationship that misses real variation.

\subsection{Synthetic vs. Real Data Augmentation}
\label{sec:single-vs-real}
Table~\ref{tab:single-vs-real} compares each single-strategy augmentation with its paired real-block augmentation.
In paired real-block augmentation, the added block is real data from the same position.

\textbf{In the \textsc{Cross-Time} source, real data performs better on average for classification and regression.}
Synthetic augmentation wins in 30.9\% to 37.6\% of paired comparisons on HomeNet and 36.4\% to 45.2\% on Speedtest.
The mean gap is negative for all three Generation Targets in both task groups.
For example, for the \textsc{Rare} Generation Target on HomeNet, the mean macro-F1 improvement is $+2.05$ percentage points for synthetic data and $+5.70$ points for real data.
LitNet shows the opposite comparison.
Synthetic augmentation wins in 63.8\% to 69.2\% of available pairs and has a mean advantage of $+2.70$ to $+2.75$ ROC-AUC points over real augmentation, although both perform worse than the no-augmentation baseline on average.

\textbf{In the \textsc{Cross-Silo} source, synthetic augmentation
often outperforms the matched real alternative.}
For the \textsc{All} and \textsc{Mix} Generation Targets on HomeNet, synthetic augmentation wins in 52.9\% and 51.3\% of paired comparisons, with mean macro-F1 gaps of $+0.48$ and $+0.20$ percentage points.
The \textsc{Rare} Generation Target is an exception, with a win rate of 49.4\% and a mean gap of $-0.04$ points.
On LitNet and Speedtest, synthetic augmentation wins in 76.3\% to 77.5\% and 59.6\% to 68.4\% of available pairs, respectively, with positive mean gaps for all available Generation Targets.
One possible explanation for the synthetic advantage is that a generator reduces some silo-specific patterns that do not transfer to the target data.

So when augmentation needs data from other silos, training a generator on these silos and adding its synthetic data yield better augmentation than adding raw records.
When augmenting with historical time blocks, real data should be used if it is available.

\section{RQ2: How Should Synthetic Strategies Be Combined for Effective Augmentation?}
\label{sec:rq3}
In this section, we compare whether combining multiple data sources and strategies (recipe-based augmentation) can outperform a single strategy.

\begin{findingbox}
\textbf{Finding 4: Combining multiple synthesis strategies has strong potential, but selecting effective recipes without oracle information remains an open problem.} 
\end{findingbox}

\subsection{Recipe-Based Augmentation vs. Best Single Strategy}
\label{sec:rq1-recipe}
Recipe-based augmentation mixes synthetic data from multiple design-space strategies into the training set, with proportions controlled by recipe weights, and the total augmentation volume is kept equal to a single-strategy baseline for fair comparison.
Building a recipe involves two selection steps: candidate selection fixes the generator and source block of each strategy, and weight optimization sets the mixture weights.
Each step can use the test block (Oracle) or the validation block (Practical), which gives the four procedures in Table~\ref{tab:recipe-merged}.
For each procedure, TPE searches 1,000 weight configurations and keeps the one that scores best on the selection block, and every recipe is compared with the best single strategy for the same context.

\textbf{Recipes beat the best single strategy much more often with oracle weight optimization.}
With candidate selection fixed, oracle weight optimization yields a higher fraction of contexts outperforming the best single strategy in all three task groups.
When weight optimization is Practical, this fraction drops sharply under both candidate-selection settings.
However, with Oracle candidate selection and Practical weights, recipes still outperform the best single strategy in 6.7\% of classification contexts and 8.3\% of regression contexts.
In the fully Practical setting, no recipe outperforms the best single strategy in the evaluated contexts.
Thus, weight optimization matters more than candidate selection, but effective weight selection remains unresolved.

\subsection{Recipe-Based Augmentation vs. Real Data Augmentation}
Table~\ref{tab:recipe-merged} compares recipe-based augmentation with real-block augmentation.
Each recipe context is paired with real blocks at the same source positions, and its task-specific improvement is compared with the best matched real block.

\textbf{Recipes beat the best real block more often with oracle weight optimization.}
Under oracle weight optimization, recipes beat the best real block in most contexts in each task group, for both Oracle and Practical candidate selection.
Under Practical weight optimization, recipes beat the best real block in at most half of the contexts in each task group.
In the fully Practical setting, the fractions are 3.3\%, 50.0\%, and 25.0\% for classification, anomaly detection, and regression, respectively.
Fully Practical recipes also improve over the no-augmentation baseline in 40.0\%, 50.0\%, and 66.7\% of contexts, respectively.
The two comparisons together highlight weight selection as a continuing challenge in the evaluated recipe search.

\begin{table*}[t]
\centering
\begin{minipage}[t]{0.48\textwidth}
\vspace{0pt}
\centering
\captionof{table}{\textbf{Mean augmentation gain by generator.}
NetFlow and telemetry results relative to real-only training.
Each evaluation setting and strategy pair has equal weight, split
equally across its runs. Bold marks the highest mean per dataset.}
\label{tab:generator-by-dataset}

\begingroup
\scriptsize
\setlength{\tabcolsep}{1.2pt}
\renewcommand{\arraystretch}{1.08}
\begin{tabularx}{\linewidth}{@{}l*{5}{>{\centering\arraybackslash}X}@{}}
\toprule
\textbf{Dataset} & \multicolumn{5}{c}{Mean improvement} \\
\cmidrule(lr){2-6}
& CTGAN & RTF & TVAE & TabSyn & NetShare \\
\midrule
\multicolumn{6}{@{}l}{\textit{Classification: $\Delta$ macro-F1 (pp)}} \\
\rowcolor{gray!12}
HomeNet-CIC1 & $+2.33$ & $\mathbf{+2.40}$ & $+1.73$ & $+1.49$ & $+1.47$ \\
HomeNet-CIC2 & $+1.93$ & $+1.30$ & $+1.93$ & $\mathbf{+1.97}$ & $+0.19$ \\
\rowcolor{gray!12}
HomeNet-Lab1 & $-0.94$ & $-0.64$ & $-0.58$ & $\mathbf{-0.45}$ & $-0.81$ \\
HomeNet-Lab2 & $+3.57$ & $+3.01$ & $+1.60$ & $\mathbf{+3.72}$ & $-1.54$ \\
\rowcolor{gray!12}
HomeNet-UNSW & $-0.05$ & $-0.04$ & $-0.02$ & $-0.05$ & $\mathbf{0.00}$ \\
\midrule
\multicolumn{6}{@{}l}{\textit{Anomaly detection: $\Delta$ ROC-AUC (pp)}} \\
LitNet & $\mathbf{-0.88}$ & $-2.20$ & $-1.11$ & $-3.55$ & $-2.82$ \\
\midrule
\multicolumn{6}{@{}l}{\textit{Regression: normalized RMSE improvement (\%)}} \\
\rowcolor{gray!12}
DoNext & $\mathbf{-0.90}$ & $-5.31$ & $-2.30$ & $-1.83$ & $-21.78$ \\
Speedtest-50K & $+0.04$ & $+0.02$ & $+0.02$ & $\mathbf{+0.08}$ & $-0.01$ \\
\bottomrule
\end{tabularx}
\par\endgroup

\vspace{1.2em}

\captionof{table}{\textbf{Generator comparison on CipherSpectrum PCAP data.}
Entries report each generator's weighted mean macro-F1 improvement over the no-augmentation baseline, in percentage points.
Positive values indicate better performance after augmentation. The higher mean improvement is shown in bold.}
\label{tab:generator-pcap}
\begingroup
\scriptsize
\setlength{\tabcolsep}{1.5pt}
\renewcommand{\arraystretch}{1.08}
\begin{tabularx}{\linewidth}{@{}l*{2}{>{\centering\arraybackslash}X}@{}}
\toprule
\textbf{Dataset} & \multicolumn{2}{c}{Mean $\Delta$ macro-F1 (pp)} \\
\cmidrule(lr){2-3}
& NetSSM & NetDiffusion \\
\midrule
CipherSpectrum & $\mathbf{+2.43}$ & $+2.01$ \\
\bottomrule
\end{tabularx}
\par\endgroup

\end{minipage}
\hfill
\begin{minipage}[t]{0.48\textwidth}
\vspace{0pt}
\centering
\captionof{table}{\textbf{Augmentation gains by downstream model.}
Baseline is real-only performance. Positive rate is the fraction
of setting--strategy pairs that improve; Mean averages gains over all pairs.
Pairs have equal weight. Bold marks the highest rate and mean per dataset.}
\label{tab:downstream-model-sensitivity}

\begingroup
\scriptsize
\setlength{\tabcolsep}{1.2pt}
\renewcommand{\arraystretch}{1.08}
\begin{tabularx}{\linewidth}{@{}ll*{3}{>{\centering\arraybackslash}X}@{}}
\toprule
Dataset & Model & Baseline & \shortstack{Positive\\rate} & Mean \\
\midrule
\multicolumn{5}{@{}l}{\textit{Classification: $\Delta$ macro-F1 (pp)}} \\
\rowcolor{gray!12}
 & \mbox{ET-BERT} & 0.556 & \textbf{80.0\%} & $\mathbf{+4.25}$ \\
\rowcolor{gray!12}
\multirow{-2}{*}{CipherSpectrum} & \mbox{YaTC} & 0.853 & 35.6\% & $+0.18$ \\
 & \mbox{LightGBM} & 0.634 & \textbf{91.4\%} & $\mathbf{+3.03}$ \\
 & \mbox{RF} & 0.616 & 69.1\% & $+1.08$ \\
\multirow{-3}{*}{HomeNet-CIC1} & \mbox{XGB} & 0.590 & 81.5\% & $+1.54$ \\
\rowcolor{gray!12}
 & \mbox{LightGBM} & 0.481 & \textbf{66.7\%} & $+2.29$ \\
\rowcolor{gray!12}
 & \mbox{RF} & 0.554 & 24.1\% & $-1.10$ \\
\rowcolor{gray!12}
\multirow{-3}{*}{HomeNet-CIC2} & \mbox{XGB} & 0.454 & 61.1\% & $\mathbf{+3.21}$ \\
 & \mbox{LightGBM} & 0.915 & 25.9\% & $-1.01$ \\
 & \mbox{RF} & 0.915 & \textbf{42.6\%} & $\mathbf{-0.08}$ \\
\multirow{-3}{*}{HomeNet-Lab1} & \mbox{XGB} & 0.910 & 16.7\% & $-0.95$ \\
\rowcolor{gray!12}
 & \mbox{LightGBM} & 0.855 & \textbf{100.0\%} & $\mathbf{+5.75}$ \\
\rowcolor{gray!12}
 & \mbox{RF} & 0.902 & 40.7\% & $+0.65$ \\
\rowcolor{gray!12}
\multirow{-3}{*}{HomeNet-Lab2} & \mbox{XGB} & 0.902 & 37.0\% & $-0.18$ \\
 & \mbox{LightGBM} & 0.788 & 14.8\% & $-0.11$ \\
 & \mbox{RF} & 0.789 & \textbf{77.8\%} & $0.00$ \\
\multirow{-3}{*}{HomeNet-UNSW} & \mbox{XGB} & 0.786 & \textbf{77.8\%} & $\mathbf{+0.02}$ \\
\midrule
\multicolumn{5}{@{}l}{\textit{Anomaly detection: $\Delta$ ROC-AUC (pp)}} \\
\rowcolor{gray!12}
 & \mbox{IForest} & 0.552 & 44.4\% & $\mathbf{-0.98}$ \\
\rowcolor{gray!12}
\multirow{-2}{*}{LitNet} & \mbox{SGD-OCSVM} & 0.778 & \textbf{50.0\%} & $-3.24$ \\
\midrule
\multicolumn{5}{@{}l}{\textit{Regression: normalized RMSE improvement (\%)}} \\
 & \mbox{RF} & 3.291 & \textbf{14.8\%} & $-6.78$ \\
\multirow{-2}{*}{DoNext} & \mbox{XGB} & 3.431 & 3.7\% & $\mathbf{-6.76}$ \\
\rowcolor{gray!12}
 & \mbox{RF} & 48.99 & \textbf{51.9\%} & $+0.02$ \\
\rowcolor{gray!12}
\multirow{-2}{*}{Speedtest-50K} & \mbox{XGB} & 48.85 & 49.6\% & $\mathbf{+0.05}$ \\
\bottomrule
\end{tabularx}
\par\endgroup

\end{minipage}
\par\vspace{-4pt}
\end{table*}

\section{RQ3: What Factors Affect the Effectiveness of Synthetic Augmentation?}
\label{sec:rq2}
In this section, we compare how augmentation amount, generator choice, and downstream-model choice affect the effectiveness of augmentation.

\subsection{Sensitivity to Augmentation Amount}
\label{sec:rq2-amount}

Holding the dataset, train/test blocks, and downstream model fixed, we compare augmentation amounts of 5\%, 25\%, and 50\% of the target block size.
Figure~\ref{fig:amout-sensitivity}
reports the positive rate of each strategy at each amount. 

\textbf{Larger amounts are relatively safe for \textsc{Self} but could be harmful for \textsc{Cross-Time} and \textsc{Cross-Silo}.}
The overall effect of the amount is small, but it follows a pattern across the Data Sources.
The three \textsc{Self} strategies improve slightly as the amount grows, from 0.423 to 0.451 for \textsc{Self}-\textsc{All}, from 0.398 to 0.431 for \textsc{Self}-\textsc{Rare}, and from 0.459 to 0.470 for \textsc{Self}-\textsc{Mix}. 
The \textsc{Self} Data Source has no temporal or silo drift, so a larger amount provides additional training data that is relatively safe. 
In contrast, \textsc{Cross-Time}-\textsc{All} drops from 0.494 to 0.456 and \textsc{Cross-Silo}-\textsc{All} drops from 0.489 to 0.420. 
\textsc{Cross-Time} and \textsc{Cross-Silo} Data Sources may carry temporal or silo drift, so a larger amount adds more shifted synthetic data and harms the downstream model. 

We therefore recommend choosing the amount based on the Data Source. 
For \textsc{Cross-Time} and \textsc{Cross-Silo}, increasing the amount should be avoided. 
Using more \textsc{Self} data is relatively safe.

\subsection{Sensitivity to Generator Choice}

Tables~\ref{tab:generator-by-dataset} and~\ref{tab:generator-pcap} compare the generators on each dataset using mean task-specific improvement over the no-augmentation baseline.

\textbf{No generator wins on all datasets.}
TabSyn has the highest mean improvement on four of the eight tabular datasets, CTGAN on two, and RTF and NetShare on one dataset each.
Having the highest mean does not necessarily imply a gain over the baseline.
For example, all five generators have negative mean improvements on DoNext and LitNet.
NetShare ranks last on five of the eight tabular datasets and has the largest mean loss on DoNext, with a normalized RMSE improvement of $-21.78\%$.
However, it has the highest mean on HomeNet-UNSW, where the differences among generators are small.
On the packet-capture dataset, NetSSM has the higher mean macro-F1 improvement of $+2.43$ percentage points, compared with $+2.01$ points for NetDiffusion.

\subsection{Sensitivity to Downstream-Model Choice}
The downstream model strongly affects whether synthetic augmentation is judged effective. 
Table~\ref{tab:downstream-model-sensitivity} gives the baseline performance, positive rate, and mean task-specific improvement of each downstream model on each dataset.

\textbf{Synthetic augmentation can help one model and harm another.}
On HomeNet-CIC2, the mean macro-F1 change ranges from $+3.21$ percentage points for XGBoost to $-1.10$ points for Random Forest, and the positive rate ranges from 66.7\% for LightGBM to 24.1\% for Random Forest.
The same qualitative pattern appears on HomeNet-Lab2, where augmentation helps LightGBM on average but harms XGBoost.
On HomeNet-CIC1 and LitNet, the models within each dataset move in the same direction but by different amounts.

\textbf{Weaker baselines can leave more room for improvement.}
On CipherSpectrum, ET-BERT starts from a much lower baseline than YaTC and obtains a larger mean macro-F1 improvement, $+4.25$ versus $+0.18$ percentage points.
On HomeNet-CIC2, XGBoost has the lowest baseline and the largest mean gain, while Random Forest has the highest baseline and a negative mean change.
These observations suggest that augmentation can be more helpful when the baseline model leaves more room for improvement.
However, HomeNet-CIC1 provides a counterexample.
LightGBM has the highest baseline performance and also obtains the largest mean macro-F1 gain of $+3.03$ percentage points.
Therefore, each augmentation strategy should be evaluated with several downstream models.

\section{Guidelines}
\label{sec:guildline}
We outline practical guidance and research directions for synthetic network data augmentation.
\subsection{For Practitioners}

\paragraph{Choose the data source according to the task.}
For classification, we recommend evaluating \textsc{Cross-Time} first because it achieves the largest mean gain and highest positive rate in our evaluation.
Its large observed losses also require checking degradation across validation contexts.
For anomaly detection and regression, retain the no-augmentation baseline as the starting point because all three sources have negative mean improvements.
If augmentation is pursued, evaluate \textsc{Self} first because it has the smallest mean losses.
\textsc{Cross-Silo} also merits evaluation.
It has the narrowest observed ranges in classification and anomaly detection, and the highest positive rate in regression.

\paragraph{Match the generation target with the deployment objective.}
Practitioners need to select the Generation Target based on the model's weakness.
\textsc{Mix} provides a reliable default because it expands underrepresented metadata
combinations.
\textsc{Rare} can improve minority-class detection but introduces higher risks because
rare regions provide limited training signals and are harder to validate.
Therefore, \textsc{Rare} samples should be filtered before deployment.

\paragraph{Use synthetic data differently for historical and cross-silo augmentation.}
Synthetic data cannot always replace additional real data.
For \textsc{Cross-Time} augmentation, real historical records are preferred when
available because they preserve actual past network behavior.
For \textsc{Cross-Silo} augmentation, directly adding raw external records can
introduce environmental mismatch. In this case, synthetic data can reduce
silo-specific artifacts and provide a safer alternative.

\paragraph{Control augmentation volume carefully.}
Increasing synthetic data volume does not always improve model utility.
Larger augmentation ratios are relatively safe for \textsc{Self} because generated
samples follow the local distribution.
For \textsc{Cross-Time} and \textsc{Cross-Silo}, increasing the amount can amplify
distribution mismatch. Practitioners should start with conservative augmentation
ratios and increase them only after validating downstream improvements.

\subsection{For the Research Community}
\paragraph{Develop adaptive augmentation systems.}
Current synthetic augmentation approaches usually rely on a fixed generation strategy and evaluate its effect only after the data have been generated. More synthetic data does not necessarily lead to better performance because useful augmentation depends on what is missing from the data and where the model still needs improvement. Adaptive augmentation could instead adjust what it generates according to these needs. It could improve rare-class coverage, expand temporal and environmental diversity, or create difficult examples that expose model weaknesses. Such a process would make augmentation more responsive to actual data and model needs while controlling distribution bias and privacy risks. 

\paragraph{Build network foundation models with valid environmental interaction.}
Network foundation models can learn transferable knowledge from large-scale and heterogeneous network data. A promising next step is to move beyond offline learning and enable these models to interact with network environments. They could observe network states, take actions, explore different conditions, and learn from the resulting outcomes. Such interaction could uncover network behaviors that are difficult to capture from historical data and support more adaptive synthetic data generation.

\section{Conclusion}

This paper presents a systematic study of synthetic data augmentation for network tasks.
We organize augmentation strategies into a 3\texttimes3 design space and measure their impact on downstream model utility in a unified benchmark.
Our evaluation shows that no augmentation strategy is universally effective and that distribution mismatch is the primary risk factor.
Among data sources, we need to balance gains with uncertainty.
Among generation targets, \textsc{Mix} is the most reliable default, while \textsc{Rare} offers larger gains with higher risks.
Combining strategies offers further potential, but the gap between oracle and practical weight optimization shows that choosing effective mixtures without test information remains an open problem.
We also summarize practical guidelines on data source, generation target, synthetic versus real data, and augmentation volume.
Practitioners should validate augmentation in the intended deployment context, across downstream models and augmentation amounts, before scaling synthetic data generation.
Future work includes adaptive augmentation systems that diagnose model weaknesses, and network foundation models that interact with the environment.

\newpage
\bibliographystyle{ACM-Reference-Format}
\bibliography{reference}

\clearpage

\appendix

\section{Ethical Considerations}
\label{app:ethics}
This study evaluates synthetic augmentation using existing network
and telemetry datasets and reports aggregate downstream performance.
The experiments assess predictive benefits and losses, but do not
establish privacy guarantees for generated data.
Synthetic data should therefore not be treated as inherently
privacy-preserving.

We will release evaluation code, experiment configurations, and
analysis outputs to support reproducibility.
Any redistribution of third-party data will follow the applicable
licenses and access restrictions.
Where redistribution is not permitted, we will provide references
to the original sources and data preparation instructions.

\section{Aggregation Details}
\label{app:aggregation-details}
An evaluation context fixes the dataset, training and test blocks, downstream model, and augmentation amount where applicable.
An atomic run is one completed downstream evaluation using a specified synthetic pool and augmentation configuration.
We first average the task-specific improvements from the corresponding evaluations within each context and source--target strategy.
Positive rate is the fraction of these averages strictly greater than zero.
We compute means, medians, and observed minimum--maximum ranges over the same averages, giving each average equal weight.

\section{Full Systematization of Prior Work}
This section expands the discussion in Section~\ref{sec:prior-work} using the Data Source and Generation Target definitions in Section~\ref{sec:design-space}.
We distinguish networking studies from work in other domains by their applications and data.
We discuss both augmentation studies and related generation methods, and distinguish adding synthetic samples to a real training set from generation for data sharing or replacement.

\paragraph{\textsc{Self}--\textsc{All} Strategy.}
\textsc{Self}--\textsc{All} Strategy trains a generator on the target
block and samples from the full distribution.
Networking studies use synthetic data for tasks and applications such as intrusion detection~\cite{rahman2024syn,kotal2024kinetgan}, traffic anomaly classification~\cite{zingo2020can}, packet and flow trace synthesis~\cite{zhang2024netdiff,zhang2025packetdiff,dowoo2019pcapgan}, protocol-constrained traffic augmentation~\cite{jiang2024netdiffusion}, and privacy-preserving telemetry retention~\cite{zhou2026prvtel}.
Studies evaluate the synthetic data by the utility of the downstream task or by statistical fidelity.

\paragraph{\textsc{Self}--\textsc{Rare} Strategy.}
\textsc{Self}-\textsc{Rare} Strategy trains a generator on the target block and generates samples from the rare regions of the target distribution. 
In networking, studies use conditional generation to synthesize the rare labels, such as minority and novel attack classes for intrusion detection\cite{melicias2024gpt,constantin2024exploring,kumar2023synthetic,chu2023improving,hossain2025explainable,zhao2024enhancing,bouzeraib2025enhancing,kostage2024enhancing,dina2022effect,alabsi2023conditional,han2021intrusion,liu2022intrusion,vu2022deep,sarkar2024flgan,nguyen2026federated,zeng2024fga,pavlik2023cyber},
minority anomaly classes for anomaly detection\cite{al2020learning,mwiga2026generative}, 
malicious classes for encrypted traffic classification\cite{wang2019flowgan,wang2020packetcgan,liang2024encrypted}, 
and underrepresented categories in general traffic classification\cite{wolf2024systematic,shin2024data,vu2017deep,wang2023study}. 

\paragraph{\textsc{Self}--\textsc{Mix} Strategy.}
\textsc{Self}--\textsc{Mix} Strategy uses a generator trained on the target block to produce samples under non-label metadata combinations absent from that block.
Several network studies condition generation on metadata.
Packet trace generation uses flow statistics and service preferences as conditions~\cite{zhang2025packetdiff}, mobile traffic generation uses urban knowledge graphs~\cite{chai2025spatio} or app usage and mobility context~\cite{liu2025poster}, and crowd-sensed measurement generation uses location and cell load~\cite{skocaj2024gumble}.
However, metadata conditioning alone does not imply that generation explicitly targets combinations absent from the target block.
Outside networking, in computer vision, quality-diversity sampling draws synthetic samples uniformly over a user-defined attribute space to cover underrepresented combinations~\cite{chang2024quality}.
In the medical domain, HealthGen targets underrepresented demographic subgroups when generating clinical time series~\cite{bing2022conditional}.

\paragraph{\textsc{Cross-Time}--\textsc{All} Strategy.}
\textsc{Cross-Time}-\textsc{All} Strategy trains a generator on a historical block of the same silo and generates the full distribution.
In networking, this strategy is used to adapt deployed detectors to drifting traffic \cite{horchulhack2022intrusion} and to transfer detectors across time \cite{lee2026scale}.
Both studies generate synthetic data from historical traffic or logs and add it to the current training dataset.
In temporal domain generalization outside networking, CODA and CTOT learn from chronological source domains and extrapolate trends to synthesize future-domain data~\cite{chang2025coda,jin2024temporal}.

\paragraph{\textsc{Cross-Time}--\textsc{Rare} Strategy.}
\textsc{Cross-Time}-\textsc{Rare} Strategy uses historical blocks of the same silo to generate the rare regions of the target distribution. 
Among the networking studies reviewed here, no study explicitly implements this strategy, and the studies discussed below come from data stream mining.
C-SMOTE and VFC-SMOTE continuously generate minority-class samples from recent stream windows to keep evolving classifiers balanced under concept drift\cite{bernardo2020c,bernardo2021vfc}, 
and elastic-window and cluster-based methods select historical rare instances that match the current data chunk for oversampling\cite{fatlawi2023elastic,czarnowski2022impact}. 

\paragraph{\textsc{Cross-Time}--\textsc{Mix} Strategy.}
\textsc{Cross-Time}--\textsc{Mix} Strategy uses a generator trained on historical blocks of the same silo to produce samples under non-label metadata combinations absent from the target block.
Among the networking studies reviewed here, no study explicitly implements this strategy.
Existing studies come from computer vision, where models must adapt to changing environments.
ACE uses style statistics collected from historical environments to transform labeled source images into the current environment's style\cite{wu2019ace}. 
Class-specific transfer extends this idea to continual adaptation \cite{marsden2022continual}. 
Style-guided repair applies it to model repair in operational environments\cite{yu2021deeprepair}. 
Adverse weather segmentation combines it with domain knowledge retention \cite{yang2024semantic}.
These methods assume past conditions can support labeled-data synthesis for the current environment.

\paragraph{\textsc{Cross-Silo}--\textsc{All} Strategy.}
\textsc{Cross-Silo}--\textsc{All} Strategy trains generators on blocks from other silos and uses their full distribution to augment the target block.
Among the networking studies reviewed here, no study explicitly implements this strategy.
Outside networking, federated learning studies train generators over distributed silos, so that synthetic data can be shared in the place of raw data~\cite{zhao2021fed,rasouli2020fedgan,yonetani2019decentralized,behera2022fedsyn,xin2020private,lomurno2022sgde,zhao2023vt,shankar2024silofuse,zhang2022data,orozco2026federated}.

\paragraph{\textsc{Cross-Silo}--\textsc{Rare} Strategy.}
\textsc{Cross-Silo}--\textsc{Rare} Strategy generates the rare target regions observed in another silo to augment the target block.
Among the networking studies reviewed here, no study explicitly implements this strategy.
Federated IDS studies address attack scarcity~\cite{feng2025cgfl,duy2024fed,sarkar2024flgan,nguyen2026federated,zeng2024fga}.
When a client generates synthetic attacks solely from its target training block and uses them to augment that block, the source is \textsc{Self} rather than \textsc{Cross-Silo}.
Outside networking, federated studies generate minority-class samples for tabular fraud detection~\cite{zhao2025fedgen} and graph node classification~\cite{li2025graphfedmig}, and share generators across silos through generator pools~\cite{lomurno2022sgde}.

\paragraph{\textsc{Cross-Silo}--\textsc{Mix} Strategy.}
\textsc{Cross-Silo}--\textsc{Mix} Strategy uses a generator trained on blocks from other silos to produce samples under non-label metadata combinations absent from the target block.
Among the networking studies reviewed here, no study explicitly implements this strategy.
Outside networking, cross-domain augmentation studies transfer attributes from a source domain to enrich the target domain, including style transfer for named entity recognition~\cite{chen2022style} and multi-target semantic segmentation~\cite{lee2022adas}.

\section{Full Dataset Specification}
\label{app:datasets}

Table~\ref{tab:data-model-instantiation-full-in-appendix} lists the complete specification of all dataset instances used in the evaluation.
For each instance, it reports the data type, the downstream task and model, the basis of silo partitioning, and the temporal span from which the epochs and blocks are constructed.

For Speedtest, the table reports a dataset-level size of 107.40 million records. Each evaluated real training block and each test block contains 50,000 sampled records. We denote this sampled configuration as Speedtest-50K in the results.

\begin{table*}[htbp]
\centering
\caption{\textbf{Datasets in our evaluation.}
For each dataset, we list its data type, task and target, supervision mode, downstream models, time span, silo definition, and block partition.}
\label{tab:data-model-instantiation-full-in-appendix}

\scriptsize
\setlength{\tabcolsep}{2pt}
\renewcommand{\arraystretch}{1.18}

\renewcommand{\tabularxcolumn}[1]{m{#1}}

\begin{tabularx}{\textwidth}{@{}
l
l
>{\hsize=0.9\hsize\linewidth=\hsize
\raggedright\arraybackslash}X
l
l
>{\hsize=1.3\hsize\linewidth=\hsize
\raggedright\arraybackslash}X
>{\hsize=0.9\hsize\linewidth=\hsize
\raggedright\arraybackslash}X
>{\hsize=0.9\hsize\linewidth=\hsize
\raggedright\arraybackslash}X
@{}}
\toprule
\textbf{Dataset} &
\textbf{Data type} &
\textbf{Task / target} &
\textbf{Supervision} &
\textbf{Models} &
\textbf{Time span / split} &
\textbf{Silo definition} &
\textbf{Scale / blocks} \\
\midrule

\rowcolor{gray!12}
HomeNet-CIC1~\cite{rahman2025unsw} &
NetFlow &
Classification;\newline
\texttt{Type} &
Supervised &
RF, XGB, LightGBM &
2021-11-02 to 2021-12-07;\newline
weekly &
destination AS from \texttt{DstIP} &
1,000,000 rows;\newline
$5 \times 5$, 25 valid blocks \\

HomeNet-CIC2~\cite{rahman2025unsw} &
NetFlow &
Classification;\newline
\texttt{Type} &
Supervised &
RF, XGB, LightGBM &
2021-12-06 to 2022-10-09;\newline
4 sparse active segments &
destination AS from \texttt{DstIP} &
707,918 rows;\newline
$4 \times 5$, 20 valid blocks \\

\rowcolor{gray!12}
HomeNet-Lab1~\cite{rahman2025unsw} &
NetFlow &
Classification;\newline
\texttt{Type} &
Supervised &
RF, XGB, LightGBM &
2023-03-22 to 2023-03-23;\newline
daily &
destination AS from \texttt{DstIP} &
38,125 rows;\newline
$2 \times 5$, 10 valid blocks \\

HomeNet-Lab2~\cite{rahman2025unsw} &
NetFlow &
Classification;\newline
\texttt{Type} &
Supervised &
RF, XGB, LightGBM &
2023-03-22 to 2023-03-27;\newline
daily &
destination AS from \texttt{DstIP} &
88,692 rows;\newline
$6 \times 5$, 30 valid blocks \\

\rowcolor{gray!12}
HomeNet-UNSW~\cite{rahman2025unsw} &
NetFlow &
Classification;\newline
\texttt{Type} &
Supervised &
RF, XGB, LightGBM &
2016-09-23 to 2016-10-12;\newline
weekly &
destination AS from \texttt{DstIP} &
933,833 rows;\newline
$4 \times 5$, 20 valid blocks \\

LitNet~\cite{damasevicius2020litnet} &
NetFlow &
Anomaly detection;\newline
\texttt{attack\_a} &
Unsupervised &
IForest, SGD-OCSVM &
2019-03-06 to 2020-01-31;\newline
monthly active blocks &
source AS from \texttt{sas} &
39.60M rows;\newline
$5 \times 5$, 18 valid blocks \\

\rowcolor{gray!12}
DoNext~\cite{schippers2025donext} &
Telemetry &
Regression;\newline
\texttt{min\_latency} &
Supervised &
RF, XGB &
2023-02-03 to 2024-08-16;\newline
monthly active blocks &
measurement location from \texttt{username} &
4.37M rows;\newline
$7 \times 4$, 23 valid blocks \\

Speedtest~\cite{ookla2022speedtest} &
Telemetry &
Regression;\newline
\texttt{avg\_lat\_ms} &
Supervised &
RF, XGB &
2019-01-01 to 2025-12-31;\newline
yearly &
continent from tile coordinates &
107.40M rows;\newline
$7 \times 5$, 35 valid blocks \\

\rowcolor{gray!12}
CipherSpectrum~\cite{wickramasinghe2025sok} &
PCAP &
Classification;\newline
\texttt{Domain} &
Supervised &
ET-BERT, YaTC &
2024-01-13 to 2024-03-08;\newline
biweekly &
destination AS from destination IP &
41,205 files;\newline
$4 \times 5$, 20 valid blocks \\

\bottomrule
\end{tabularx}
\end{table*}

\section{Complete Evaluation Framework}
\label{app:pipeline}
This section presents the framework that turns the Data Source--Generation Target design space of
Section~\ref{sec:design-space} into a measurement instrument. The
framework runs as a four-stage pipeline. It first pretrains all
applicable generators on every source block, then generates synthetic
pools for every Generation Target type and size, then builds augmented training
sets under augmentation policies, and finally evaluates every augmented set against all downstream models. 

We fix dataset, silo, block, model, metric, and augmentation amount to ensure downstream evaluation differences are attributable to synthesis strategies only. We also leverage the simple dependency structure between stages to run the tasks within each stage in parallel, implementing a Docker-based scheduling system for concurrent execution.

\paragraph{Stage 1: Generator Pretraining} %
The first stage trains every applicable generator on every source
block. 
Because source blocks do not share records, the training tasks are independent,
and the scheduling system runs them concurrently across blocks and
generators. All generators are
trained before any downstream experiment starts, so later stages treat
trained generators as fixed artifacts.

\paragraph{Stage 2: Synthetic Pool Generation}

The second stage produces synthetic pools. A pool is the set of records generated by one trained generator from one source block under one
Generation Target type and one size. We denote it by
\[
P(g,\databoundaries_{t,s},q),
\]
where $g$ is the generator, $\databoundaries_{t,s}$ is the Data Source
block, and $q\in\{\textsc{all},\textsc{rare},\textsc{mix}\}$ is the
Generation Target type. 
The \textsc{All} pool uses unconditional generation from the source
distribution. The \textsc{Rare} pool targets low-frequency label regions
of the target block through conditional generation.
The \textsc{Mix} pool targets metadata combinations over non-label
attributes that do not occur in the target block. 
For each trained generator, we generate one pool per
Generation Target type at each of three sizes, 5\%, 25\%, and 50\% of the target
block size. These sizes are the augmentation amounts $\alpha$ used in
Stage 3. As in Stage 1, the generation tasks are independent and run in
parallel. A cell may contain multiple concrete pools because a cell may
contain multiple source blocks and generators.

\paragraph{Stage 3: Augmentation Policies}

The third stage builds augmented training sets. We evaluate three settings: no augmentation, augmentation with real records from other blocks, and synthetic augmentation using single-strategy or recipe-based policies.

The first setting is the baseline without augmentation. Training uses only target block $\databoundaries_{T-1,s}$.

The second setting is real-block augmentation. We add real records from
cross-time blocks or cross-silo blocks to the target block, under the
same augmentation amount $\alpha$. This setting provides a real-data reference for
the synthetic strategies.

The third setting is synthetic augmentation, under a single-strategy or
a recipe-based policy. Single-strategy augmentation assigns the entire
budget to one cell. Given an augmentation amount $\alpha$, it selects the pool $P$ of
size $\alpha\,|\databoundaries_{T-1,s}|$ from the cell and adds the
whole pool to the target block,
\[
\databoundaries^{\mathrm{aug}}_{T-1,s}
=
\databoundaries_{T-1,s}
\cup
P.
\]

\textbf{Recipe-Based Augmentation.} A recipe distributes the same budget over multiple cells. It
keeps the total amount fixed and changes how that amount is split. For
example, a recipe may allocate part of the budget to
\textsc{cross-time}$\times$\textsc{all}, part to
\textsc{self}$\times$\textsc{mix}, and part to
\textsc{cross-silo}$\times$\textsc{rare}. Building a recipe involves
two selection steps. First, one concrete pool must be selected for each cell, since
a cell may contain multiple source blocks and generators. Let
$\mathcal{C}$ denote the set of available cells and $\mathcal{G}_c$ the
set of concrete pools in cell $c$. Candidate selection chooses one pool
$g_c^\star \in \mathcal{G}_c$ for each cell. Second, the recipe chooses
a weight vector
\[
\mathbf{w} = \{w_c\}_{c\in\mathcal{C}},
\qquad
w_c \ge 0,
\qquad
\sum_{c\in\mathcal{C}} w_c = 1.
\]
Cell $c$ then contributes $w_c\,\alpha\,|\databoundaries_{T-1,s}|$
records sampled from $g_c^\star$. Single-strategy augmentation is the
special case where one cell receives the full weight, so the recipe
space contains all single strategies.
We search the weight space with the Tree-structured Parzen Estimator (TPE). 

\paragraph{Stage 4: Downstream Evaluation}

The fourth stage trains downstream models on every augmented training
set and evaluates them on the corresponding test blocks. Each augmented set is paired with every downstream model for its dataset, and the scheduler runs these tasks in parallel.

\section{Sensitivity to Random Seeds}
\label{app:seed-sensitivity}

Table~\ref{tab:seed-sensitivity-main-comparison} compares the main-text results with the mean and standard deviation across nine random seeds (42, 43, 44, 45, 46, 50, 60, 80, and 100) under the same evaluation contexts.
The generated pools are fixed, while the seeds control downstream
training and synthetic-sample selection.

\begin{table*}[t]
\centering
\scriptsize
\setlength{\tabcolsep}{3pt}
\renewcommand{\arraystretch}{1.12}
\caption{\textbf{Comparison of main-text results with results across random seeds.}
Each cell reports the result shown in the main-text heatmap, followed by
the mean $\pm$ sample standard deviation across seeds
42, 43, 44, 45, 46, 50, 60, 80, and 100.
}
\label{tab:seed-sensitivity-main-comparison}
\begin{tabular*}{\textwidth}{@{\extracolsep{\fill}}llccc@{}}
\toprule
Dataset & Data source & \textsc{All} & \textsc{Rare} & \textsc{Mix} \\
& & \multicolumn{3}{c}{Main-text result / Nine-seed mean $\pm$ SD} \\
\midrule
HomeNet-CIC1 & \textsc{Self} & $+1.853 / +1.770 \pm 0.221$ & $+1.401 / +1.437 \pm 0.091$ & $+1.483 / +1.553 \pm 0.090$ \\
 & \textsc{Cross-Time} & $+3.671 / +3.593 \pm 0.133$ & $+1.668 / +1.654 \pm 0.097$ & $+3.005 / +3.062 \pm 0.073$ \\
 & \textsc{Cross-Silo} & $+1.798 / +1.858 \pm 0.064$ & $+0.906 / +0.922 \pm 0.104$ & $+1.182 / +1.138 \pm 0.075$ \\
\midrule
HomeNet-CIC2 & \textsc{Self} & $+2.049 / +2.134 \pm 0.466$ & $-1.008 / -0.645 \pm 0.219$ & $+2.702 / +2.923 \pm 0.154$ \\
 & \textsc{Cross-Time} & $+3.646 / +3.746 \pm 0.395$ & $+0.456 / +0.769 \pm 0.256$ & $+1.686 / +2.009 \pm 0.206$ \\
 & \textsc{Cross-Silo} & $+2.142 / +2.205 \pm 0.184$ & $-0.151 / +0.212 \pm 0.239$ & $+1.668 / +1.966 \pm 0.232$ \\
\midrule
HomeNet-Lab1 & \textsc{Self} & $+0.065 / +0.148 \pm 0.119$ & $-1.622 / -1.747 \pm 0.202$ & $+0.061 / +0.007 \pm 0.062$ \\
 & \textsc{Cross-Time} & -- & -- & -- \\
 & \textsc{Cross-Silo} & $-0.544 / -0.618 \pm 0.061$ & $-1.404 / -1.379 \pm 0.125$ & $-0.654 / -0.662 \pm 0.049$ \\
\midrule
HomeNet-Lab2 & \textsc{Self} & $+1.607 / +1.864 \pm 0.473$ & $+4.029 / +4.152 \pm 0.397$ & $+0.656 / +0.656 \pm 0.000$ \\
 & \textsc{Cross-Time} & $+2.094 / +2.027 \pm 0.200$ & $+6.127 / +6.140 \pm 0.094$ & $+1.295 / +1.228 \pm 0.105$ \\
 & \textsc{Cross-Silo} & $-1.047 / -1.292 \pm 0.367$ & $+4.630 / +4.506 \pm 0.132$ & $-0.738 / -0.907 \pm 0.094$ \\
\midrule
HomeNet-UNSW & \textsc{Self} & $-0.044 / -0.037 \pm 0.016$ & $-0.050 / -0.050 \pm 0.012$ & $+0.008 / +0.009 \pm 0.007$ \\
 & \textsc{Cross-Time} & $-0.065 / -0.063 \pm 0.013$ & $-0.020 / -0.022 \pm 0.008$ & $-0.021 / -0.019 \pm 0.009$ \\
 & \textsc{Cross-Silo} & $-0.056 / -0.062 \pm 0.009$ & $-0.022 / -0.016 \pm 0.012$ & $-0.015 / -0.015 \pm 0.008$ \\
\midrule
LitNet & \textsc{Self} & $-0.852 / -2.184 \pm 1.743$ & -- & $-0.411 / -2.285 \pm 2.655$ \\
 & \textsc{Cross-Time} & $-4.033 / -5.290 \pm 1.640$ & -- & $-3.984 / -5.419 \pm 1.652$ \\
 & \textsc{Cross-Silo} & $-1.787 / -2.837 \pm 1.831$ & -- & $-1.609 / -2.753 \pm 1.517$ \\
\midrule
DoNext & \textsc{Self} & $-1.710 / -0.655 \pm 0.721$ & $-4.822 / -6.931 \pm 1.043$ & $-0.303 / +0.437 \pm 0.492$ \\
 & \textsc{Cross-Time} & $-6.557 / -1.583 \pm 1.899$ & $-23.054 / -5.043 \pm 6.767$ & $-6.142 / -0.893 \pm 1.998$ \\
 & \textsc{Cross-Silo} & $-1.214 / -0.400 \pm 0.469$ & $-16.469 / -1.040 \pm 5.800$ & $-0.640 / +0.141 \pm 0.462$ \\
\midrule
Speedtest-50K & \textsc{Self} & $-0.007 / +0.005 \pm 0.042$ & $-0.056 / -0.043 \pm 0.040$ & $+0.075 / +0.114 \pm 0.048$ \\
 & \textsc{Cross-Time} & $-0.041 / -0.018 \pm 0.046$ & $-0.040 / -0.020 \pm 0.037$ & $+0.165 / +0.170 \pm 0.045$ \\
 & \textsc{Cross-Silo} & $-0.052 / -0.042 \pm 0.036$ & $+0.100 / +0.111 \pm 0.034$ & $+0.130 / +0.126 \pm 0.038$ \\
\bottomrule
\end{tabular*}
\end{table*}

\end{document}